\documentclass[pre, twocolumn, preprintnumbers, amsmath, amssymb, nofootinbib, floatfix, superscriptaddress]{revtex4}

\usepackage{graphicx, bm, xcolor, bbold}
\usepackage{enumerate}
\usepackage[normalem]{ulem} 
\usepackage[breaklinks]{hyperref}

\makeatletter
\def\graphicscale{\twocolumn@sw{0.3}{0.4}}
\def\graphicthreescale{\twocolumn@sw{0.3}{0.4}}

\begin{document}

\title{Quantum Ising systems  coupled to single-frequency quantum
  oscillators}

\author{Ettore Vicari}
\affiliation{Dipartimento di Fisica dell'Universit\`a di Pisa,
  Largo Pontecorvo 3, I-56127 Pisa, Italy}

\date{\today}

\begin{abstract}
We study the quantum correlations of a quantum many-body Ising system,
${\cal S}$, interacting with a surrounding environment, ${\cal E}$,
consisting of one or more oscillators, assuming that the global system
is in its ground state.  We focus on two models: (i) a quantum Ising
ring, i.e., a quantum Ising chain with periodic boundary conditions,
in which all spins are homogeneously coupled to a central oscillator;
and (ii) a quantum Ising ring in which each spin is locally coupled to
an independent oscillator, with all oscillators having the same
frequency. In both cases, the oscillators couple to the longitudinal
spin operators, which are associated with the order parameter of the
continuous quantum transition of the isolated Ising ring and with the
magnetization discontinuity along its first-order quantum transition
line. We analyze quantum correlations within the subsystem ${\cal S}$
and investigate their dependence on the oscillator frequency in the
environment ${\cal E}$, as well as on the strength of the coupling
between ${\cal S}$ and ${\cal E}$. We use renormalization-group and
finite-size scaling frameworks to characterize the effects of ${\cal
  E}$ on the long-range quantum correlations within the Ising ring,
both near its quantum critical regimes and along its first-order
transition line. We also discuss the phase diagrams of the models in
the space of Hamiltonian parameters. In particular, for the quantum
Ising ring locally coupled to independent oscillators, the phase
diagram exhibits disordered and ordered phases separated by quantum
Ising transitions, even at finite values of both the coupling to the
oscillator environment and the oscillator frequency.
\end{abstract}

\maketitle

\section{Introduction}
\label{intro}

Any subsystem of an isolated quantum many-body system composed of
multiple components can be regarded as an open system in contact with
an environment consisting of the remainder of the global system. Owing
to its interaction with the environment, the dynamics of an individual
subsystem is effectively nonunitary, while the global system evolves
unitarily~\cite{Zurek-82, Zurek-03}. Various paradigmatic composite
models have been considered to investigate the decoherence properties
of subsystems. These include the so-called {\em central-spin} models,
in which one or a few qubits are globally coupled to a many-body
environment (see, e.g., Refs.~\cite{Gaudin-76, PS-00, CPZ-05,
  QSLZS-06, RCGMF-07, CFP-07, YZL-07, CP-08, Zurek-09, BESSS-10,
  DQZ-11, WL-12, NDD-12, SND-16, JH-17, V-18, FCV-19, RV-19, HGMPM-19,
  LZZ-19, LSSWY-21, YZWS-25}); models in which a single spin is
locally coupled to a many-body environment~\cite{RCGMF-07, LHMC-08,
  VPM-15, YZ-20}; {\em sunburst} spin models, in which sets of qubits
are locally coupled to a many-body
system~\cite{FRV-22,FRV-22-2,MS-23,FT-23,MS-24}; {\em stacked} quantum
many-body systems~\cite{BYZB-20, BBSD-21, MFPH-23,FPV-23,RV-26}; and
Dicke-Ising models coupled to cavity modes (see, e.g.,
Refs.~\cite{GM-11,GM-12,Zhang-etal-14,RHGS-20,SS-24,LHS-25}), among
others. The quantum correlations and decoherence properties of the
subsystems crucially depend on the global properties of the state,
including whether a given subsystem effectively belongs to an ordered
or disordered quantum phase or lies close to a quantum transition,
where large-scale correlations
develop~\cite{SGCS-97,Sachdev-book,RV-21,PV-24}.

In this paper, we further investigate the quantum correlations of
composite many-body systems. We consider quantum Ising rings, i.e.,
quantum Ising chains with periodic boundary conditions, coupled to
single-frequency oscillators, and focus on two models. The first model
is a natural extension of the central-spin model~\cite{RV-21}, in
which the central spin is replaced by a single central oscillator that
is homogeneously coupled to all spins of the quantum Ising ring. We
refer to this model as the COQIM. In fact, the COQIM can be regarded
as a Dicke-Ising model in which the cavity mode is coupled to the
longitudinal spin operators, in contrast to the coupling to transverse
spin operators most commonly considered in the literature (see, e.g.,
Refs.~\cite{GM-11,GM-12,Zhang-etal-14,RHGS-20,SS-24,LHS-25}). The
second model consists of a quantum Ising ring in which each spin is
locally coupled to an independent oscillator, with all oscillators
having the same frequency. We refer to this model as the LOQIM. In
both cases, the oscillators couple to the longitudinal spin operators,
which are associated with the order parameter of the continuous
transition of the isolated Ising ring. Both models, with either global
or local oscillator couplings, preserve translational invariance along
the ring and a global ${\mathbb Z}_2$ symmetry.

In both the COQIM and LOQIM, the Ising ring can be regarded as the
subsystem under observation, ${\cal S}$, while the oscillators play
the role of the environment, ${\cal E}$. We analyze the quantum
correlations within ${\cal S}$ in the ground state of the global
system, ${\cal S}\oplus{\cal E}$, focusing on regimes in which ${\cal
  S}$ develops long-range correlations. In particular, we investigate
how a weak interaction between ${\cal S}$ and ${\cal E}$ affects the
scaling behavior of ${\cal S}$, both near the continuous quantum
transition (CQT) and along the first-order quantum transition (FOQT)
line of the quantum Ising ring. Within the renormalization-group (RG)
and finite-size scaling (FSS) frameworks, we develop scaling theories
that account for the interaction with the oscillators and their
frequency at the CQT and FOQTs of the Ising ring. We then characterize
how the quantum correlations of the Ising ring depend on the strength
of the coupling between the two subsystems and on the oscillator
frequency. Moreover, we investigate the phase diagrams of the global
models in the space of their Hamiltonian parameters. The theoretical
predictions are tested through numerical simulations based on the
density-matrix renormalization-group (DMRG)
algorithm~\cite{Schollwock-05}.

The composite model that we study can be regarded as a simplified
version of the so-called spin-boson model, in which each spin of a
quantum Ising system is coupled to an infinite set of independent
quantum oscillators with a continuous distribution of frequencies
(see, e.g.,
Refs.~\cite{CL-83,Leggett-etal-87,AF-09,WRVB-09,GWD-12,Vojta-12,WLA-22,
  WTS-05,WVTC-05,WT-05}). Here, we consider a simplified environment
consisting of single-frequency oscillators, which allows us to
identify and characterize several scaling regimes of the quantum
correlations in the quantum Ising ring.

The paper is organized as follows. In Sec.~\ref{qiIsosc}, we introduce
the composite spin-boson models considered in this work and define the
observables used to monitor the critical behavior of the quantum Ising
ring within the global system. In Sec.~\ref{scacoqutr}, we investigate
the scaling effects of weak interactions between the quantum Ising
ring and the oscillator environment when the ring is in a critical
regime, within RG and FSS frameworks. In Sec.~\ref{foqtbeh}, we focus
on the FOQT line of the Ising ring and show that peculiar FSS
behaviors emerge in this regime as well. We also demonstrate how the
corresponding scaling functions can be computed by exploiting
effective Rabi models~\cite{Rabi-36,Braak-11,HPP-15}. In
Sec.~\ref{finitekl}, we discuss the phase diagrams of both the COQIM
and LOQIM for finite values of the oscillator couplings and their
frequency. Finally, in Sec.~\ref{conclu}, we summarize our results and
draw our conclusions. In App.~\ref{fsstheory} we report a summary of
the FSS framework that we use in the paper. Moreover, additional
details on the derivations of some of the formulas used in the paper
are provided in App.~\ref{purity} and \ref{proofeqbound}.

\section{Quantum Ising rings coupled to oscillators}
\label{qiIsosc}

\subsection{Quantum Ising chains}
\label{quIsi}

The nearest-neighbor quantum Ising chain in a transverse field $g$ is
a paradigmatic model showing a CQT and a {\em magnetic} FOQT line
driven by the longitudinal field $h$. Its Hamiltonian reads
\begin{equation}
  \hat H_I(g,h) = - \sum_{x=1}^L \left[ J\,\hat\sigma^{(1)}_x
  \hat\sigma^{(1)}_{x+1}
  + g\, \hat\sigma^{(3)}_x + h \,\hat\sigma^{(1)}_x\right] ,
  \label{hedef}
\end{equation}
where $\hat\sigma_x^{(k)}$ are Pauli matrices ($k=1,2,3$) defined on
the $x$th lattice site. We consider quantum Ising rings with $L$
sites, i.e., quantum Ising chains with periodic boundary conditions,
with $\hat\sigma^{(k)}_x=\hat\sigma^{(k)}_{L+x}$, which preserve
translational invariance (no boundaries are present) and the ${\mathbb
  Z}_2$ symmetry when $h=0$.  Without loss of generality, we assume $J
= 1$ and $g>0$. We also set $\hbar = 1$.

At zero temperature and for $g=g_I=1$, $h=0$, the model~\eqref{hedef}
undergoes a continuous quantum transition, separating a disordered
phase ($g > g_I$) from an ordered one ($g<g_I$).  See, e.g.,
Refs.~\cite{LSM-61,Katsura-62,Pfeuty-70,BMD-70,BG-85,Sachdev-book,RV-21}.

The quantum critical behavior around $g_I$ belongs to the
two-dimensional Ising universality class, with critical exponents
$\nu=1$ and $\eta=1/4$.  These exponents respectively govern the
divergence of the correlation length $\xi$ of the critical modes,
$\xi\sim |g-g_I|^{-\nu}$, and the algebraic decay of the two-point
correlation function $G(x)$ at criticality, $G(x)\sim |x|^{-\eta}$.
At $g=g_I$ the critical gap of quantum Ising rings scales as
$\Delta_{Ic} = \pi/(2 L) +O(L^{-2})$, corresponding to a dynamic
exponent $z=1$.

For any $g<g_I$, the longitudinal field drives FOQTs along the $h=0$
line, with the spontaneous breaking of the ${\mathbb Z}_2$ symmetry in
the thermodynamic limit.  For any $g<g_I$ and for $|h|\to 0$, the
magnetized states $|+\rangle$ and $|-\rangle$ along the longitudinal
direction are the ground states of the system for $h>0$ and $h<0$,
respectively, giving rise to a discontinuous infinite-volume
longitudinal magnetization $m_0$:~\cite{Pfeuty-70}
\begin{equation}
  \lim_{h\to 0^\pm} \lim_{L\to\infty} M = \pm \, m_0, \qquad m_0 = (1
  - g^2)^{1/8},
  \label{sigmasingexp}
\end{equation}
where
\begin{equation}
  M = \langle \Phi_0(g,h) | \hat m_l | \Phi_0(g,h) \rangle, \quad
  \hat m_l \equiv {1\over L} \sum_x \hat\sigma_x^{(1)},
  \label{lomagn}
\end{equation}
and $|\Phi_0(g,h)\rangle$ is the ground state.  The degeneracy of the
magnetized states is lifted at finite $L$ by exponentially suppressed
quantum tunneling effects between the states $|\pm
\rangle$. Therefore, the eigenstates $|S_\pm\rangle$ are even and odd
superpositions of the magnetized states $|\pm\rangle$. The difference
between the lowest energy levels of a quantum Ising ring for $g<1$ and
$h=0$ is given by
\begin{equation}
  \Delta_I(g) = 2 \sqrt{{1-g^2\over \pi L}} g^L
  \left[ 1 + {3(1+g^2)\over 8 (1-g^2) L} + O(L^{-2})\right].
  \label{deltalpbc}
\end{equation}

\subsection{Quantum Ising ring coupled to one central oscillator}
\label{glocou}

We now consider a quantum Ising ring, i.e., a quantum Ising chain of
size $L$ with periodic boundary conditions, globally coupled to a
central quantum oscillator. We refer to this composite system as the
COQIM. In this model, the quantum Ising ring is identified with the
subsystem ${\cal S}$ under observation, while the central oscillator
plays the role of the environment ${\cal E}$. The homogeneous
longitudinal coupling to the central oscillator is described by the
Hamiltonian
\begin{eqnarray}
 \hat H_g(g,\omega,u) = \hat H_I(g,0) + \hat H_o(\omega)
  + \hat H_{o I}(u),
  \label{longcoH}
\end{eqnarray}
where $\hat H_I$ is the Ising-chain Hamiltonian (\ref{hedef}), and
\begin{eqnarray}
  \hat H_o(\omega) &=& \omega\, \hat a^\dagger \hat a,\label{oscH}\\
  \hat H_{oI}(u) &=& u\,(\hat a^\dagger + \hat a) \,\hat \Sigma,
\quad     \hat \Sigma = \sum_x \hat\sigma_x^{(1)} = L \hat m_l ,
    \label{Sigmadef}  
  \label{oiscH}
\end{eqnarray}
where $\hat a$ is the bosonic operator associated with an oscillator of
frequency $\omega$. The Hamiltonian $\hat H_g$ preserves translational
invariance along the ring and a global ${\mathbb Z}_2$ symmetry under
the simultaneous transformations
\begin{eqnarray}
  \hat\sigma_x^{(1)}\to -\hat\sigma_x^{(1)},\qquad \hat a \to - \hat a.
  \label{z2syml}
\end{eqnarray}
Note that, due to this ${\mathbb Z}_2$ symmetry, the ground-state
longitudinal magnetization $M=\langle \hat m_l \rangle$ vanishes for
any Hamiltonian parameter.

\subsection{Quantum Ising ring  locally coupled to many oscillators}
\label{locou}

We now consider a quantum Ising ring in which each spin is coupled to
an independent quantum oscillator. All oscillators are identical and
have the same frequency $\omega$. We refer to this model as the
LOQIM. The corresponding many-body Hamiltonian is
\begin{eqnarray}
 \hat H_l(g,\omega,v) = \hat H_I(g,0) + \hat H_{ox}(\omega)
  + \hat H_{oIx}(v),
  \label{longcoHx}
\end{eqnarray}
where
\begin{eqnarray}
  \hat H_{ox}(\omega) &=& \omega\, \sum_x \hat a_x^\dagger \hat a_x,
    \label{oscHx}\\
  \hat H_{oIx}(v) &=& v\,\sum_x (\hat a_x^\dagger + \hat a_x)
  \,\hat\sigma_x^{(1)} ,
  \label{lscocox}
\end{eqnarray}
where $\hat a_x$ are bosonic operators located at each site.  This
composite model is more complex: the quantum Ising ring is again
identified as the subsystem ${\cal S}$ under observation, and the $L$
oscillators as the environment ${\cal E}$.

Again, the Hamiltonian $\hat H_l$ is invariant under site translations
along the ring, and also invariant under a global ${\mathbb Z}_2$
symmetry under the simultaneous transformations
\begin{eqnarray}
  \hat\sigma_x^{(1)}\to -\hat\sigma_x^{(1)},\quad \hat a_x \to - \hat a_x.
  \label{z2symlx}
\end{eqnarray}
Again, due to this ${\mathbb Z}_2$ symmetry, the ground-state
longitudinal magnetization $M$ vanishes.

\subsection{Observables}
\label{obsdef}

We focus on the ground state of the composite system,
\begin{equation}
  \hat\rho_0 = | \Phi_0 \rangle
  \langle \Phi_0 |.
  \label{matdens0}
\end{equation}
We define the two-point correlation function
\begin{eqnarray}
  G(x-y) = {\rm Tr}\,[\hat\rho_0 \,
  \hat \sigma_{x}^{(1)} \hat \sigma_{y}^{(1)}],
  \label{twopg}
\end{eqnarray}
where we used the translation invariance along the ring.  From the
two-point function we can also derive the susceptibility and
second-moment length scale, defined as
\begin{eqnarray}
\chi &=& \sum_x G(x)=\widetilde{G}(0),\label{defchi}\\
\xi^2 &=& {1\over 4 \sin^2(\pi/L)}
     {\widetilde{G}(0) - \widetilde{G}(p_{\rm min})
       \over \widetilde{G}(p_{\rm min})},
\label{xidef}
\end{eqnarray}
where $\widetilde{G}(p) = \sum_{x} e^{-ipx} G(x)$ and $p_{\rm min} =
2\pi/L$ is the minimum nonzero momentum along the ring.  We also
define the ratio
\begin{eqnarray}
  R_\xi = \xi/L,
  \label{defrxi}
\end{eqnarray}  
and Binder-like parameter
\begin{eqnarray}
  R_B = {{\rm Tr}\,(\rho_0 \, \hat \mu_2^2)
\over [ {\rm Tr}\,(\rho_0 \,\hat \mu_2)]^2},\qquad
  \hat \mu_2 = {1\over L^2}
  \sum_{xy}\hat\sigma^{(1)}_x\hat\sigma_y^{(1)}.
  \label{Udef}
\end{eqnarray}

One may also consider mixed observables involving also the quantum
oscillators.  For example, 
\begin{eqnarray}
B &=& {\rm Tr}[\hat\rho_0\,(a^\dagger + a) \, \hat m_l],\label{Bdef}\\
B_x &=& {\rm Tr} [\hat\rho_0\,(a_x^\dagger + a_x) \,\hat
  \sigma_x^{(1)}],\label{Bxdef}
\end{eqnarray}
respectively for COQIM and LOQIM.

\subsection{Decoherence functions}
\label{decfunc}

To study the coherence properties of the subsystems of the spin-boson
models, we consider the reduced density matrices associated with the
Ising ring ($\hat\rho_{\cal S}$) and the ancillary subsystem of quantum
oscillators ($\hat\rho_{\cal E}$) corresponding to the ground state of the
global system,
\begin{equation}
  \hat\rho_{\cal S} = {\rm Tr}_{\cal S} \, \hat\rho_0,
  \qquad \hat\rho_{\cal E} = {\rm Tr}_{\cal S}\,\hat\rho_0,
  \label{rhoIO}
\end{equation}
where ${\rm Tr}_{\cal E}$ and ${\rm Tr_{\cal S}}$ denote the partial
traces over the respective counterparts.

The coherence properties of the interactions between the subsystems
are expected to significantly depend on the global model parameters.
They can be quantified through the purity $P_{\cal S}$ and the
corresponding decoherence factor $Q$, defined as
\begin{equation}
  P_{\cal S} = {\rm Tr} \big[ \hat\rho_{\cal S}^2 \big],\qquad
  Q = 1 - P_{\cal S}.
  \label{Qdef}
\end{equation}
Exploiting the Schmidt decomposition for bipartitions of pure
states~\cite{NielsenChuang}, one can easily prove that $P_{\cal
  E}=P_{\cal S}$ where $P_{\cal E}={\rm Tr} \big[ \rho_{\cal E}^2
  \big]$, and therefore the decoherence factor $Q$ is unique.  The
purity allows us to also define a corresponding second R{\'e}nyi
entanglement entropy as $S_{\rm R} = - {\rm ln} \, P_{\cal S}$.

The decoherence factor is limited between $Q=0$ (corresponding to a
pure reduced state) and $Q\to 1$ (corresponding to a completely
incoherent many-body state).  Since $Q$ must be an even function of
the coupling $\lambda$ between the subsystems (they are $u$ and $v$ in
the two composite COQIM and LOQIM that we consider), we expand it at
small $\lambda$ as
\begin{equation}
  Q \approx {1\over 2} \lambda^2 \chi_Q + O(\lambda^4),
  \qquad \chi_Q\equiv
  {\partial^2 Q\over \partial \lambda^2}\bigg|_{\lambda=0},
\label{chiqdef}
\end{equation}
where $\chi_Q$ keeps the role of ``decoherence susceptibility''.

\section{Scaling behavior at the quantum-Ising-ring criticality}
\label{scacoqutr}

In this section we discuss the scaling behaviors of the quantum Ising
ring coupled to oscillators at its quantum transition at $g=g_I$, for
the cases when the spins are globally coupled to a central oscillator
(COQIM) and when they are locally coupled to identical oscillators
(LOQIM).  We address this issue within RG and FSS
frameworks~\cite{CPV-14,RV-21}.  Since we study the {\em distortion}
of the scaling behavior at the quantum Ising transitions of the
isolated Ising ring, we require smalle deviations from
the critical point $g_I$, i.e.,
\begin{equation}
  |r| \ll 1,  \qquad  r \equiv g-g_I,
\label{rdef}
\end{equation}
and also sufficiently small values of the frequency $\omega$ and the
coupling $u$.

\subsection{Finite-size scaling in the central-oscillator model}
\label{ffssca}

We now focus on the quantum Ising ring coupled to a central
oscillator, cf. Eq.~(\ref{longcoH}), and analyze the universal scaling
effects of the global interaction at the CQT of the quantum Ising
chain, in the vicinity of $g=g_I$. Our analysis is based on RG and FSS
frameworks. A summary of the main aspects of FSS theory for CQTs is
provided in App.~\ref{fsstheory}.

\subsubsection{Renormalization-group analysis of the perturbation}
\label{rganapertglo}

The FSS behaviors of the COQIM at the CQT point $g=g_I$ can be
derived by extending the standard FSS laws discussed in
App.~\ref{fsstheory}, to include the scaling variables associated with
the relevant parameters of its Hamiltonian, namely, $r$, $\omega$ and
$u$.

To derive the relevant scaling variables, we must determine the RG
dimensions of the Hamiltonian parameters $r$, $\omega$ and $u$. This
is straightforward for the Ising coupling $g$, indeed the RG dimension
of $r=g-g_I$ is $y_r=1/\nu=1$, and the frequency $\omega$ which must
be compared with the typical energy scale of the critical modes, i.e.,
$L^{-z}$ with $z=1$.  The RG dimension $y_u$ of the coupling $u$,
controlling the interaction term $\hat H_{oI}$ in Eq.~(\ref{longcoH}),
can be obtained through a heuristic argument based on the natural
assumption that the central bosonic operator $\hat a$ does not
contribute to the RG dimension of the interaction term $\hat
H_{oI}$. This is analogous to the situation in the central-spin
model~\cite{RV-19}. Therefore, from the viewpoint of RG scaling at the
Ising fixed point, the interaction term $\hat H_{oI}$ plays the same
role as the interaction associated with an external longitudinal
field, such as the term proportional to $h$ in Eq.~(\ref{hedef}). This
argument implies that the RG dimension of the coupling $u$ should
coincide with that of the longitudinal magnetic field $h$ at the
standard Ising transition, yielding $y_u=y_h$.

A more rigorous derivation of the RG dimension $y_u$ can be obtained
by analyzing the RG scaling of the interaction term in the effective
action obtained after integrating out the bosonic degrees of freedom
(see, e.g., Ref.~\cite{Leggett-etal-87}).  The contribution related to
$u$ in this effective action takes the form
\begin{eqnarray}
  S_{\rm int}=-{u^2\over2}
  \int\!d\tau\,d\tau'\,e^{-\omega|\tau-\tau'|}\,\Sigma(\tau)\Sigma(\tau')
  \label{globalsint}
\end{eqnarray}  
where $\Sigma(\tau)$ is the path-integral variable corresponding to the
operator $\hat \Sigma =\sum_x\hat\sigma_x^{(1)}$.
Then, since the RG
dimension of the action term $S_{\rm int}$ vanishes, we derive the
relation $2y_u - 2 z - 2 + 2y_\phi=0$, thus
\begin{equation}
  y_u = 1 + z - y_\phi = y_h = \frac{15}{8}.
  \label{yuder}
\end{equation}

The above RG dimensions leads to the definition of the scaling
variables
\begin{eqnarray}
  Y_r = r L^{y_r},\quad Y_\omega = \omega L^z, \quad Y_u = u
  L^{y_u},
  \label{scavar}
\end{eqnarray}
and also the related $Y_\kappa = Y_u^2/Y_\omega = \kappa
L^{2y_u-z}$.

\subsubsection{Finite-size scaling of the observables}
\label{fssobsglo}

The FSS behavior of the ground-state two-point function $G(x)$,
cf. Eq.~(\ref{twopg}), can be derived by extending the standard FSS
laws discussed in App.~\ref{fsstheory}, adding a dependence on 
the further scaling variables $Y_\omega$ and $Y_u$. Theefore,
we expect
\begin{eqnarray}
  G(x,r,\omega,u,L)
   \approx
  L^{-2y_\phi}{\cal G}(x/L,Y_r,Y_\omega,Y_u),
  \label{gsca}
\end{eqnarray}
in the FSS limit keeping $x/L$ and the other scaling variables $Y_\#$
fixed, where $y_\phi=1/8$ is the RG dimension of the order-parameter
field in the 2D Ising universality class.  The above FSS behavior for
$G(x)$ implies that the susceptibility $\chi$ and the ratios $R_\xi$
and $R_B$ behave as
\begin{eqnarray}
  \chi(r,\omega,u,L) &\approx& L^{1-\eta}
       {\cal A}(Y_r,Y_\omega,Y_u),
  \label{chisca}\\
  R_\#(r,\omega,u,L) &\approx& {\cal R}_\#(Y_r,Y_\omega,Y_u),
  \label{rxiusca}
  \end{eqnarray}
where $1-\eta=3/4$, and $R_\#$ stays for $R_\xi$ and $R_B$.  Note that
the above scaling relations are expected to be universal apart from
trival normalizations of the arguments, and also a multiplicative
factor in the case of $\chi$. 

Moreover, the coherence and entanglement properties, as quantified by
the decoherence functions introduced in Sec.~\ref{decfunc}, are
expected to exhibit FSS behaviors in the vicinity of the Ising-ring
critical point~\cite{RV-21}. A natural FSS ansatz for the decoherence
factor, previously proposed and tested numerically for various
composite many-body models~\cite{RV-19,FRV-22}, is
\begin{eqnarray}
Q(r,\omega,u,L) \approx {\cal Q}(Y_r,Y_\omega,Y_u),
  \label{qscanb}
  \end{eqnarray}
  from which one derives the power-law FSS of the
  decoherence susceptibility,
\begin{eqnarray}
  \chi_Q(r,\omega,L)
  \approx {\partial^2 {\cal Q} \over \partial u^2}\bigg|_{u=0}=
  L^{2 y_u} {\cal C}(Y_r,Y_\omega), 
  \label{qscanb2}
\end{eqnarray}
where $2 y_u = 15/4$.
The power-law divergence of the decoherence susceptibility $\chi_Q$
indicates that the coherence properties of ${\cal S}$ are strongly
affected by its coupling to the central oscillator. This behavior
should be contrasted with that expected when the Ising ring is in its
paramagnetic phase, i.e., for $g>g_c$, where $\chi_Q$ is expected to
grow proportionally to the system volume~\cite{RV-21}, namely,
$\chi_Q\sim L$.

We also mention that FSS ans\"atze can be also derived for observables
involving bosonic operators, such as the observable $B$ defined in
Eq.~(\ref{Bdef}), for which we expect
\begin{eqnarray}
  B(r,\omega,u,L) \approx
  L^{-y_b} {\cal B}(Y_r,Y_\omega,Y_u),
  \label{qsca}
\end{eqnarray}
where $y_b=y_\phi=1/8$.

The convergence to the above asymptotic scaling behaviors is affected
by scaling corrections arising from various sources, see
App.~\ref{fsstheory}. In particular, the leading irrelevant operator
at the Ising fixed point gives rise to corrections scaling as
$L^{-\omega_c}$, with $\omega_c=2$~\cite{CHPV-02,PV-02}.  However, for
the susceptibility $\chi$ and the ratios $R_\xi$ and $R_B$, the
leading scaling corrections originate from analytic contributions to
the free energy~\cite{CPV-14,RV-21}, giving rise to $O(L^{-3/4})$
corrections, see also App.~\ref{fsstheory}.  These decay more slowly
than those associated with the leading irrelevant RG perturbation.

We finally mention that the high-frequency limit $\omega\gg L^{-z}$,
corresponding to $Y_\omega\to\infty$ can be best studied by rewriting
the Hamiltonian (\ref{longcoH}) as
\begin{eqnarray}
\hat H_g&=&\hat H_I(g,0)+\omega\,\hat b^\dagger\hat b-\kappa\,\hat \Sigma^2,
  \label{Hg2} \\
  \hat b &=& \hat a+{u\over\omega}\hat \Sigma,\qquad
  \kappa={u^2\over\omega}\ge 0.
\nonumber
\end{eqnarray}
Therefore, for $Y_\omega \gg 1$ the second term can be dropped,
obtaining the effective Hamiltonian
\begin{equation}
  \hat H_g \approx \hat H_I(g,0) - \kappa\,\hat \Sigma^2.
  \label{hgeff}
\end{equation}
Therefore, in the large-$Y_\omega$ limit we expect that the FSS
functions depend on $Y_r$ and $Y_\kappa$.

\subsubsection{Numerical results}
\label{numresfss}

The above FSS predictions are checked numerically through DMRG
simulations, using suitable truncations of the Hilbert space. In
particular, both the bond dimension and the number of retained
oscillator levels are systematically increased to verify the
convergence of the results.\footnote{The DMRG computations use a
matrix-product state made of the oscillator followed by the spins in
the folded order $0,L-1,1,L-2,\dots$. The ring is closed
exactly. Computations for $L\le128$ at $g=g_I$ use up to $D=256$
states and 30 oscillator levels.\label{footnoteDMRG}}

For simplicity, we restrict our numerical checks to the critical point
$r=0$, corresponding to $Y_r=0$. For all the observables considered,
namely, the susceptibility $\chi$, the ratios $R_\xi$ and $R_B$, the
decoherence susceptibility $\chi_Q$, and the mixed observable $B$, the
numerical results for system sizes up to $L=128$ show very good
agreement with the predicted FSS behaviors (larger systems were not
needed to establish this agreement).

\begin{figure}[!t]
  \includegraphics*[width=0.9\columnwidth]{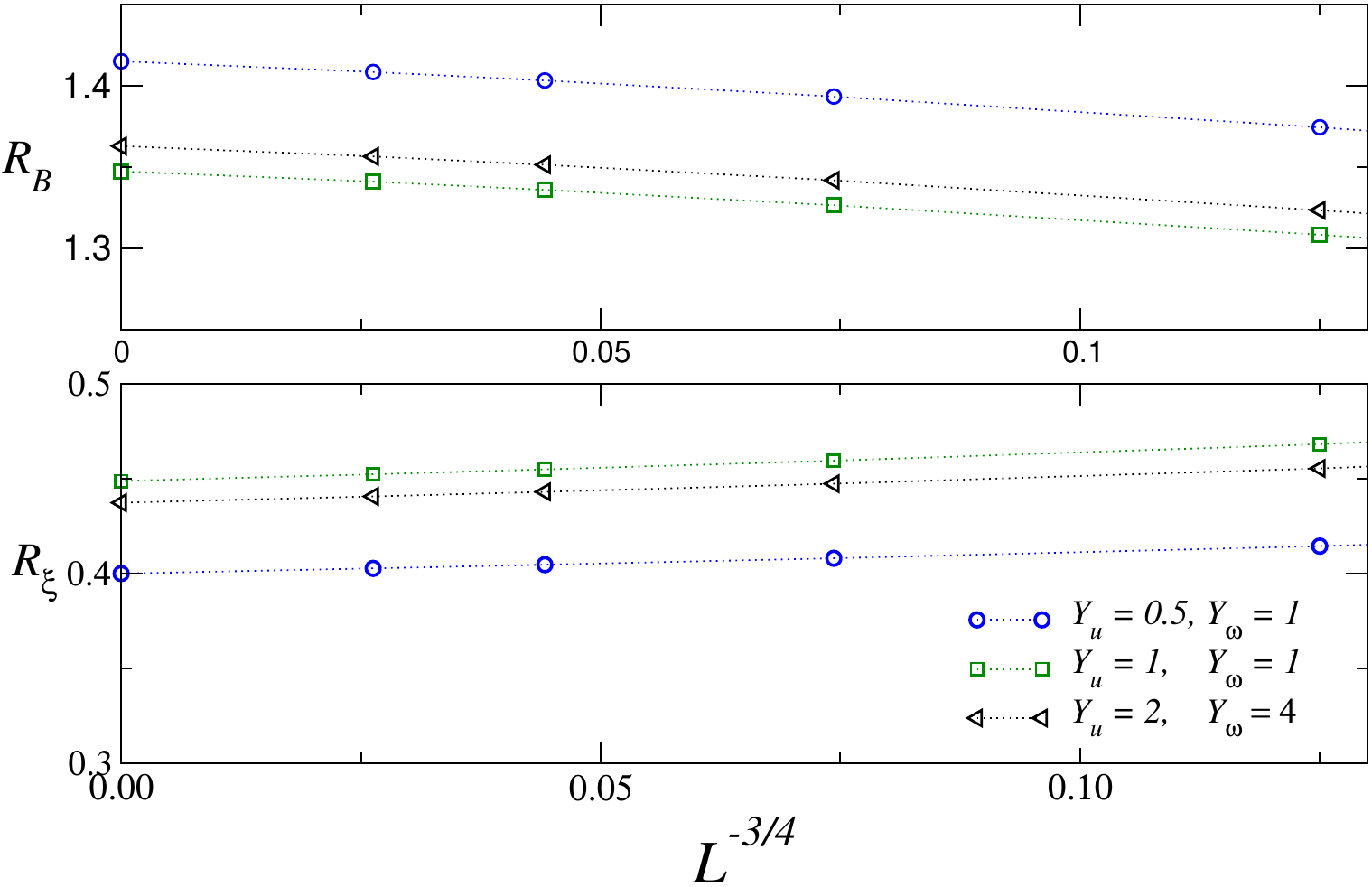}
  \caption{Numerical results for the ratios $R_\xi$ (bottom) and $R_B$
    (top) of the COQIM, at fixed values of the scaling variables $Y_u$
    and $Y_\omega$, for several values of $L$ up to $L=128$, versus
    $L^{-3/4}$ which is the expected power-law suppression of the
    scaling corrections, see App.~\ref{fsstheory}. The data along the
    $y$-axis represents the large-$L$ extrapolations of the data using
    the ansatz $R_\# \approx {\cal R}_\# + a_1\,L^{-3/4} + a_2
    \,L^{-3/2}$. The dotted lines connecting the data are drawn to
    guide the eyes.}
 \label{figgsscoglo}
\end{figure}

As an illustration, Fig.~\ref{figgsscoglo} shows the results for
$R_\xi$ and $R_B$ at selected fixed values of $Y_\omega$ and $Y_u$,
for increasing sizes of the Ising ring up to $L=128$. Both quantities
appear to approach constant values as $L\to\infty$, fully supporting
the FSS predictions reported in Eqs.~(\ref{chisca}) and
(\ref{rxiusca}). The other observables exhibit similarly good
agreement with the corresponding FSS predictions.

To illustrate the behavior of the decoherence susceptibility with
respect to variations of the coupling $u$ around $u=0$, which is
expected to diverge as $L^{15/4}$ [see Eq.~(\ref{qscanb2})], we report
their estimates for $L=16,\,20,\,24$ for $Y_\omega=1$ and
$Y_\omega=4$:
\begin{eqnarray} L^{-\frac{15}{4}} \chi_Q &\approx&
  0.61748, \, 0.61772,\, 0.61786, \quad (Y_\omega
  =1),\quad \label{chiqglo}\\ L^{-\frac{15}{4}} \chi_Q &\approx&
  0.13163, \, 0.13165,\, 0.13167, \quad (Y_\omega =4), \nonumber
\end{eqnarray}
where the uncertainty affects at most the last digit.
They appear to
converge to a constant, supporting the scaling prediction reported in
Eq.~(\ref{qscanb2}). The above numbers can be extrapolated to large
$L$ using the expected scaling corrections, fitting them to $a + b
L^{-2}$ (where the leading scaling correction is expected to come from
the leading irrelevant operator which has $\omega_c=2$), obtaining
${\cal C}(0,1)\approx 0.61815$ and ${\cal C}(0,4)\approx 0.13170$.

\subsection{Finite-size scaling for the model locally coupled
to many oscillators}
\label{ffsscax}

We now consider the LOQIM with local spin-boson interactions, i.e.,
the case described by the Hamiltonian (\ref{longcoHx}), and discuss
the corresponding FSS behavior at the quantum Ising transition of the
quantum Ising ring.

\subsubsection{Renormalization-group analysis of the perturbation}
\label{rganapertlo}

The RG dimensions of the Hamiltonian parameters $r$ and $\omega$ are
the same as the case of the central oscillators. On the other hand,
the RG dimension $y_v$ of the spin-boson coupling $v$ is expected to
differ from $y_u$ of the model with the central oscillator.  Indeed,
the corresponding action term after integrating out the bosonic modes
of the oscillators is given by
\begin{eqnarray}
  S_{\rm int}=-{v^2\over2}
  \sum_x\int\!d\tau\,d\tau'\,
  e^{-\omega|\tau-\tau'|}\,\sigma_x(\tau)\sigma_x(\tau'),
 \label{localsint}
\end{eqnarray}
where $\sigma_x(\tau)$ is the path-integral variable corresponding to
the operator $\hat\sigma_x^{(1)}$.  An RG analysis
at the Ising fixed point would give $2 y_v - 1 - 2z + 2 y_\phi = 0$,
thus
\begin{equation}
  y_v = y_h - \frac{1}{2} = \frac{11}{8}.
  \label{yvder}
\end{equation}
Therefore, the scaling variable associated with $v$ must be
\begin{eqnarray}
  Y_v = v  L^{y_v}.   \label{scavarv} 
\end{eqnarray}
Note that the starting assumption of the heuristic argument presented
in Sec.~\ref{rganapertglo} for the central-oscillator model cannot be
applied to the LOQIM. Specifically, in the latter case, the
central-oscillator operator is assumed not to contribute to the RG
scaling dimension of the interaction term. This assumption does not
hold for the LOQIM because the independent oscillators at different
sites are uncorrelated, so their contributions add incoherently, in a
manner analogous to those of random fields.

It is worth noting that quantum Ising rings locally coupled to many
oscillators share the same critical exponents with the sunburst models
with ancillary spins, i.e., quantum Ising rings where the longitudinal
spin operators $\hat\sigma_x^{(1)}$ are locally coupled to isolated
qubits~\cite{FRV-22,FRV-22-2}.

\subsubsection{Scaling of the observables}
\label{fssobslo}

Then the ground-state observables are expected to develop FSS
behaviors that are analogous to those reported in Sec.~\ref{ffssca}
for the model with the central oscillator, with $u$ and $Y_u$ replaced
by $v$ and $Y_v$. Exceptions concern the decoherence susceptibility,
which is expected to scale as
\begin{eqnarray}
  \chi_Q(r,\omega,L)
  &\approx& L^{2 y_v} {\cal C}(Y_r,Y_\omega),\quad
  2 y_v = \frac{11}{4},
  \label{qscanb2v}
\end{eqnarray}
and the mixed observable $B_x$, which behaves as
\begin{eqnarray}
  B_x(r,\omega,v,L) \approx
  L^{-y_b} {\cal B}(Y_r,Y_\omega,Y_v),\qquad y_b=\frac{5}{8}.
  \label{qscax}
\end{eqnarray}

For LOQIMs we can also obtain scaling ansatz for the thermodynamic
limit, by taking the $L\to\infty$ limit of FSS equations keeping the
Hamiltonian parameters fixed. Recalling that at the critical point the
correlation length diverges as $\xi \approx |r|^{-\nu}$ and that $Y_r
= (L/\xi)^{y_r}= L/\xi$, we may rewrite the FSS of the two-point
function as
\begin{eqnarray}
  G(x,r,\omega,v,L)
   \approx
  \xi^{-2y_\phi}{\cal G}(x/\xi,\omega \xi^z, v \xi^{y_v},\xi/L),
  \label{gsca2}
\end{eqnarray}
and take the infinite-volume limit $\xi/L\to 0$, obtaining
\begin{eqnarray}
  G_\infty(x,r,\omega,v)
   \approx
  \xi^{-2y_\phi}{\cal G}_\infty(x/\xi,\omega \xi^z, v \xi^{y_v}).
  \label{gsca3}
\end{eqnarray}
Note that this thermodynamic limit does not exist for the quantum
Ising rings coupled to a central oscillator.

\subsubsection{Numerical analyses}
\label{numresfsslo}

The FSS predictions for the LOQIM are also checked numerically.  As
before, the simulations are based on the DMRG method, and convergence
is checked by systematically increasing the number of states retained
in the computations, namely, the bond dimension and the number of
oscillator levels. The computation method is analogous to that used
for the COQIM, see footnote~\ref{footnoteDMRG}.

\begin{figure}[!t]
  \includegraphics*[width=0.9\columnwidth]{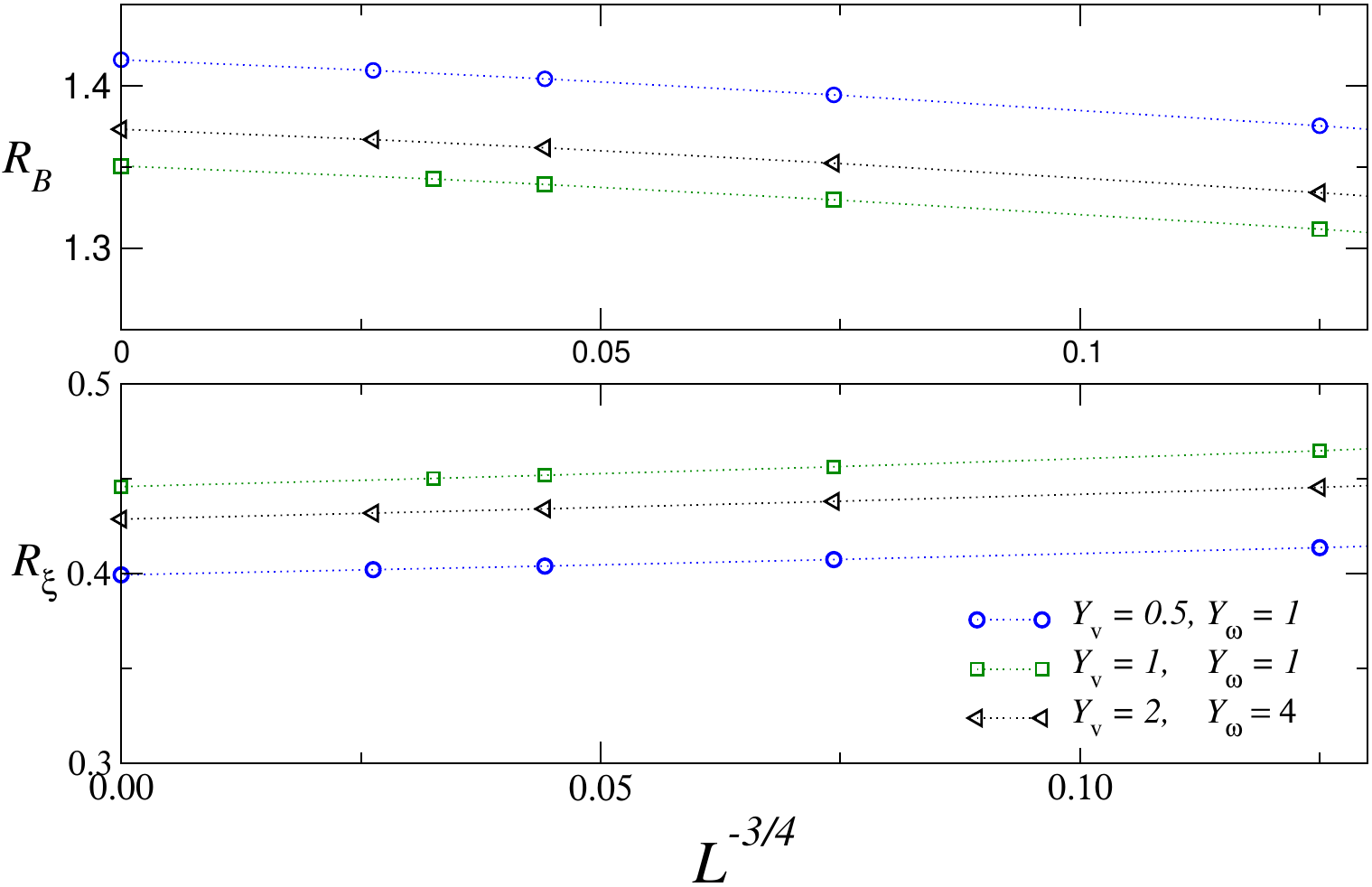}
  \caption{Numerical results for the ratios $R_\xi$ (bottom) and $R_B$
    (top) of the LOQIM, at fixed values of the scaling variables $Y_v$
    and $Y_\omega$, for several values of $L$ up to $L=128$, versus
    $L^{-3/4}$ which is the expected power-law suppression of the
    scaling corrections. The data along the $y$-axis represents the
    large-$L$ extrapolations of the data using the ansatz $R_\#
    \approx {\cal R}_\# + a_1\,L^{-3/4} + a_2 \,L^{-3/2}$.}
 \label{figgsscoloc}
\end{figure}

We again restrict our numerical checks to the critical point $r=0$,
thus $Y_r=0$. The DMRG results for all the observables considered,
namely, the susceptibility $\chi$, the ratios $R_\xi$ and $R_B$, the
decoherence susceptibility $\chi_Q$, and the mixed observable $B_x$,
show good agreement with the FSS predictions derived in
Sec.~\ref{fssobslo}. Here, we report only some representative results
for $R_\xi$ and $R_B$, at selected fixed values of $Y_\omega$ and
$Y_v$ (see Fig.~\ref{figgsscoloc}). The data for system sizes up to
$L=128$ appear to approach constant values as $L\to\infty$, fully
supporting the FSS predictions reported in Eqs.~(\ref{chisca}) and
(\ref{rxiusca}). The other observables exhibit similarly good
agreement with their corresponding FSS predictions.

We also report some results the decoherence susceptibility with
respect to variations of the coupling $v$ around $v$, which is
expected to diverge as $L^{11/4}$ [see Eq.~(\ref{qscanb2v})]. We
report their estimates for $L=16,\,20,\,24$ for $Y_\omega=1$ and
$Y_\omega=4$:
\begin{eqnarray}
  L^{-\frac{11}{4}} \chi_Q &\approx&
  0.62364, \, 0.62381,\, 0.62390, \quad (Y_\omega
  =1),\quad \label{chiqloc}\\
  L^{-\frac{11}{4}} \chi_Q &\approx&
  0.13615, \, 0.13614,\, 0.13612, \quad 
  (Y_\omega =4),
  \nonumber
\end{eqnarray}
where the uncertainty affects at most the last digit.  They converge
to a constant, supporting the FSS behavior predicted by
Eq.~(\ref{qscanb2v}).

\section{Finite-size scaling along the first-order transition line of
  the Ising ring}
\label{foqtbeh}

We now discuss the effects of the interaction with the oscillators
along the FOQT line of the Ising ring, i.e., for $g<g_I$, considering
sufficiently small values of the oscillator frequency and of
the spin-boson coupling, which is $u$ for the central-oscillator model
and $v$ for the model with local oscillator couplings.

We again address the problem within the FSS framework, which has also
been developed for FOQTs (see, e.g.,
Refs.~\cite{CNPV-14,PRV-18-fo,RV-18,RV-21,PV-24}). We treat the
interaction with the ancillary oscillator system as a perturbation,
particularly when its characteristic energy scale, set by $\omega$, is
also small. We recall that, at a FOQT, the gap $\Delta_I(g)$ of the
quantum Ising ring is exponentially suppressed with increasing system
size, cf. Eq.~(\ref{deltalpbc}).

\subsection{Effective Rabi models projecting to the lowest
  Ising-ring eigenstates}
\label{projlowest}

At $g<1$ the two lowest states of the ring are $|S_+\rangle$ and
$|S_-\rangle$, which are respectively even and odd superpositions of
the lowest magnetized levels $|\pm \rangle$ along the longitudinal
direction determined by $\sigma_x^{(1)}$, and are split by
$\Delta_I(g)\sim e^{-b(g) L}$, cf. Eq.~(\ref{deltalpbc}). All other
states are separated by an $O(1)$ gap $\Delta_2$, more precisely
$\Delta_2 = 4(1-g) + O(L^{-2})$ for periodic boundary
conditions~\cite{Pfeuty-70,CNPV-14}.  When $u$ (or $v$) and $\omega$
are of order $\Delta_I(g)$, we can obtain an effective Hamiltonian by
projecting onto the two even and odd states $|S_\pm\rangle$ of the
Ising ring for $g<1$.  Using the approximate relation $\langle S_+
|\hat\sigma^{(1)}_x| S_- \rangle \approx m_0$, for the model with the
central oscillator we obtain
\begin{eqnarray}
  \hat H_g &\approx& E_0+\Delta_I\,|S_-\rangle\langle S_-|+ \omega\,\hat
  a^\dagger\hat a \label{effg}\\
  && + \;m_0\,u\,L\,(\hat a+\hat a^\dagger)\,\hat \tau^{(1)},
  \nonumber
\end{eqnarray}
where $\hat\tau^{(1)}$ is the Pauli matrix such that $\hat \tau^{(1)}
|S_\pm\rangle = |S_\mp\rangle$.  Therefore, we recover an effective
quantum Rabi model~\cite{Rabi-36,Braak-11,HPP-15} with Hamiltonian (in
unit of the split $\Delta_I$)
\begin{eqnarray}
  \hat H_{g,{\rm R}} &=& |S_-\rangle\langle S_-| + Z_\omega \,\hat
  a^\dagger \hat a+ Z_u\,(\hat a+\hat a^\dagger)\,\hat \tau^{(1)},
    \label{HgRdefglo}\\
Z_\omega &=& {\omega\over \Delta_I(g)},\qquad
Z_u =  {m_0(g)\,u\, L\over \Delta_I(g)},
\label{Zouvar}
\end{eqnarray}
where $m_0(g)$ and $\Delta_I(g)$ are reported in
Eqs.~(\ref{sigmasingexp}) and (\ref{deltalpbc}).

An analogous mapping into the Rabi model can be done for the model
with local couplings to oscillators.  By projecting to the two lowest
states, we obtain
\begin{eqnarray}
  \hat H_l &\approx&
  E_0+\Delta_I\,|S_-\rangle\langle S_-|
    +\omega\sum_x\hat
    a_x^\dagger\hat a_x \label{projloc1}\\
    &+& m_0\,v\,\hat \tau^{(1)}\sum_x(\hat a_x+\hat
    a_x^\dagger).
    \nonumber
\end{eqnarray}
Then, we define the collective-mode zero-momentum operator
\begin{equation}
  \hat a = \frac{1}{\sqrt{L}} \sum_x \hat a_x,\qquad
  [\hat a,\hat a^\dagger]=1,
  \label{adefloc}
  \end{equation}
and $L-1$ operators $\hat c_j$ associated with the orthogonal modes.
This allows us to write the effective Hamiltonian in Eq.~(\ref{projloc1})
as
\begin{eqnarray}
\hat H_l &\approx &E_0+\Delta_I\,|S_-\rangle\langle S_-|
+m_0\,v L^{1/2}\,(\hat a+\hat
a^\dagger)\,\hat \tau^{(1)} \nonumber\\
&+&\omega\,\hat a^\dagger\hat a
+\omega\sum_{j=1}^{L-1}\hat c_j^\dagger\hat c_j.
\label{effl}
\end{eqnarray}
Since the boson operators $\hat c_j$ do not couple with the rest of
the effective Hamiltonian, they are in their lowest state (zero boson
number) in the global ground state, so that we can neglect their
contributions. Therefore, we again obtain an effective Rabi model,
with Hamiltonian
\begin{eqnarray}
  \hat H_{l,{\rm R}} &=& |S_-\rangle\langle S_-| + U_\omega \,\hat
  a^\dagger \hat a+ U_v \,(\hat a+\hat
  a^\dagger)\,\hat \tau^{(1)},
  \label{HgRdefx}  \\
U_\omega &=& {\omega\over \Delta_I(g)},\qquad
U_v = {m_0(g)\,v\, \sqrt{L} \over \Delta_I(g)},
\label{Uouvar}  
\end{eqnarray}
in unit of the energy split $\Delta_I(g)$.

\subsection{Quantum Ising ring coupled to a central oscillator}
\label{coscfoqt}

We follow the same ideas underlying the FSS description of FOQTs in
Ising systems driven by an external magnetic
field~\cite{CNPV-14,PRV-18-fo,RV-21,PV-24}. The relevant scaling
variables can be identified from the couplings appearing in the
corresponding effective Rabi model, Eq.~(\ref{HgRdefglo}). These are
$Z_u$ and $Z_\omega$, defined in Eq.~(\ref{Zouvar}). The variable
$Z_u$ is proportional to the ratio between the energy change induced
by the perturbation associated with $u$ and the exponentially
suppressed gap of the unperturbed Ising ring~\cite{CNPV-14}, while
$Z_\omega$ is given by the ratio between the gap of the unperturbed
ancillary system and that of the Ising ring. Similar scaling
variables have also been introduced for quantum Ising rings coupled to
a central spin~\cite{RV-19,V-18}.

Within the FSS framework, we define the FSS limit $L\to\infty$ keeping
the scaling variables $Z_u$ and $Z_\omega$ fixed.  The decoherence
factor defined in Eq.~\eqref{Qdef} is expected to behave as~\cite{RV-21}
\begin{equation}
  Q(g,\omega,u,L) \approx {\cal Q}(Z_u,Z_\omega),
  \label{purityscafo}
\end{equation}
which implies
\begin{equation}
  \chi_Q(g,\omega,L) \approx
      {m_0^2\,L^2\over \Delta_I^{2}}\,{\cal C}(Z_\omega).
  \label{chiqscafo}
\end{equation}
Since $\Delta_I(g)$ is exponentially suppressed with increasing $L$,
this implies that the coherence shows an exponentially rapid drop
around $u=0$.  Corrections to the above FSS are expected to get
suppressed exponentially with increasing $L$.

The relation with the Rabi model (\ref{HgRdefglo}) also implies that
the scaling functions can be obtained from computations restricted to
the Rabi model. For example, one can determine the scaling function
associated with the decoherence susceptibility $\chi_Q$ by computing
the ground state of the effective Rabi model $H_{g,{\rm R}}$ in the
small $Z_u$ limit, obtaining (see App.~\ref{purity} for its
derivation)
\begin{equation}
  {\cal C}(X) = 4\,(1+X)^{-2}.
  \label{cxrabi}
\end{equation}

Numerical DMRG computations nicely confirm the above scaling
relations.\footnote{We checked the convergence of the DMRG results
with increasing the bond dimension and the levels of the oscillators
(we used bond dimensions up to 64, and oscillator levels up to 24),
obtaining a good accuracy.}  The large-$L$ convergence of the results
turns out to be very fast. For example, at $g=1/2$ we find (i) $
\chi_Q \Delta_I^2 /(m_0^2 L^2) = 1.00007,\, 1.00000$ for $L=6,\,12$ at
$Z_\omega=1$, to be compared with the prediction ${\cal C}(1) = 1$;
(ii) $\chi_Q \Delta_I^2/(m_0^2 L^2) = 2.5602,\, 2.5600$, for
$L=6,\,12$ at $Z_\omega=1/4$ (the uncertainty is on the last figure of
the above numbers) to be compared with the prediction ${\cal C}(1/4) =
64/25=2.56$. Analogous results are obtained for other values of $g<1$.

We finally note that the scaling functions obtained from the Rabi
model should also encode the phase transition reported in
Ref.~\cite{HPP-15}, in the particular limit $Z_\omega\to 0$ with the
ratio $s=Z_u^2/Z_\omega$ kept fixed.\footnote{Indeed, in this limit,
the decoherence factor ${\cal Q}$ of the Rabi model develops a
singularity at $s=1/4$, taking the values ${\cal Q}=0$ for $s<1/4$ and
${\cal Q}=[1-(4s)^{-2}]/2>0$ for $s>1/4$. This behavior has also been
checked numerically.} However, we have not investigated this issue
further.

\subsection{The case of local couplings to identical oscillators}
\label{fnfoqtfd}

We now discuss the behavior at the FOQT of the Ising ring locally
coupled to identical independent oscillators associated with each site
of the chain.  Again, the relevant scaling variables can be identified
from the corresponding effective Rabi model (\ref{HgRdefx}), i.e.,
$U_v$ and $U_\omega$ defined in Eq.~(\ref{Uouvar}).  Therefore the
decoherence factor is expected to scale as
\begin{equation}
  Q(g,v,\omega,L) \approx {\cal Q}(U_v,U_\omega),
\label{purityscafo3}
\end{equation}
and
\begin{equation}
  \chi_Q(g,\omega,L) \approx {m_0^2\,L\over \Delta_I^{2}}\,{\cal C}(U_\omega).
  \label{chiqscafox}
\end{equation}
Again, the scaling functions can be computed within the corresponding
effective Rabi model (\ref{HgRdefx}), therefore they are identical to
those for the central-oscillator model, in particular see
Eq.~(\ref{cxrabi}) for the decoherence susceptibility.

Again, numerical DMRG computations fully support the above scaling
relations.\footnote{The convergence of the DMRG results is checked
with increasing the bond dimension and the levels of the oscillators
(we used bond dimension up to 96, and up to 8 levels per oscillator).}
For example, at $g=1/2$ and $L=12$ we find $ \chi_Q \Delta_I^2/(m_0^2
L) = 1.00000$ at $U_\omega=1$, to be compared with the prediction
${\cal C}(1) = 1$, and $\chi_Q \Delta_I^2/(m_0^2 L) = 2.56000$, at
$U_\omega=1/4$ (the uncertainty is on the last figure), to be compared
with the prediction ${\cal C}(1/4) = 64/25$. Analogous results are
obtained for other values of $g$.\footnote{We note that
the above FSS behaviors are similar to those found within the sunburst
models studied in Refs.~\cite{FRV-22,FRV-22-2}, with the factor
$L^{1/2}$ corresponding to the $\sqrt{n}$ of the sunburst model.}

\section{Phase diagram for finite spin-boson coupling}
\label{finitekl}

In this section we discuss the phase diagram of the COQIM and LOQIM,
for finite values of the deviation $r=g-g_I$ from the critical point
of the isolated Ising ring, the oscillator frequency $\omega$ and the
spin-boson couplings $u$ and $v$.

\subsection{Global coupling to one oscillator}
\label{glophadia}

In the case of global coupling, Hamiltonian (\ref{longcoH}), the
${\mathbb Z}_2$ symmetry (\ref{z2syml}) is always spontaneously broken
for any nonzero finite coupling $u$ and any $g$, i.e.,
\begin{equation}
  \lim_{L\to\infty} {\rm Tr}[\hat \rho_0\,\hat m_l^2] = 1
  \label{mlone}
\end{equation}
for any finite nonzero $u$, and $g$ and $\omega$.  This is essentially
related to the fact that the coupling between the quantum oscillator
and the global spin operator $\hat \Sigma = \sum_x\hat\sigma^{(1)}_x$,
see Eq.~(\ref{Hg2}), gives rise to nonlocal infinite-range
ferromagnetic interactions proportional to $\hat \Sigma^2$, with an
effective coupling $\kappa = u^2/\omega$.  This statement can be made
rigorous by some considerations leading to the inequality (see
App.~\ref{proofeqbound} for its proof)
\begin{eqnarray}
  1 \ge {\rm Tr}[\hat\rho_0\,\hat m_l^2] \ge 1 - {g\over\kappa L}.
 \label{bound}
\end{eqnarray}
This implies that  the ground-state square longitudinal magnetization
approaches one in the large-$L$ limit for any $g>0$ and $\kappa>0$,
proving that the global ${\mathbb Z}_2$ symmetry gets spontaneously
broken for any finite $u$.  Therefore no disordered phases occur for
$u\neq 0$, and therefore no phase transitions outside the line $u=0$.

Note that the line $u=0$ is singular for every $g$, not only for
$g>g_I$, indeed the ground-state expectation value of $\hat{m}_l^2$
jumps from $m_0^2$ to one also for $g<g_I$. The change from unbroken
to broken symmetry occurs for $g\ge g_I$ only.

\subsection{Local couplings to many oscillators}
\label{lophadia}

In the case of the LOQIM the arguments of Sec.~\ref{glophadia} do not
apply.  The local interaction with identical quantum oscillators do
not induce nonlocal infinite-range ferromagnetic interactions.
Indeed, in this case the analogous transformation leading to
Eq.~(\ref{Hg2}) gives
\begin{eqnarray}
\hat H_l&=&\hat H_I(g,0)+\omega\,\sum_x \hat b_x^\dagger\hat b_x-\kappa L,
  \label{Hg2x} \\
  \hat b_x &=& \hat a_x+{v\over\omega}\hat \sigma_x^{(1)},
  \qquad \kappa={v^2\over\omega}\ge 0,
\nonumber
\end{eqnarray}
giving rise to an irrelevant constant $-\kappa L$.

Disordered and ordered phases appear for finite values of the
Hamiltonian parameters $v$ and $\omega$.  In particular, we expect
that the composite model at $g=g_I=1$ does not remain {\em critical}.
Since the whole system has a global ${\mathbb Z}_2$ symmetry, we may
still have Ising-like transitions, but their positions
is expected to shift to
other values of $g$.

\begin{figure}[!t]
  \includegraphics*[width=0.9\columnwidth]{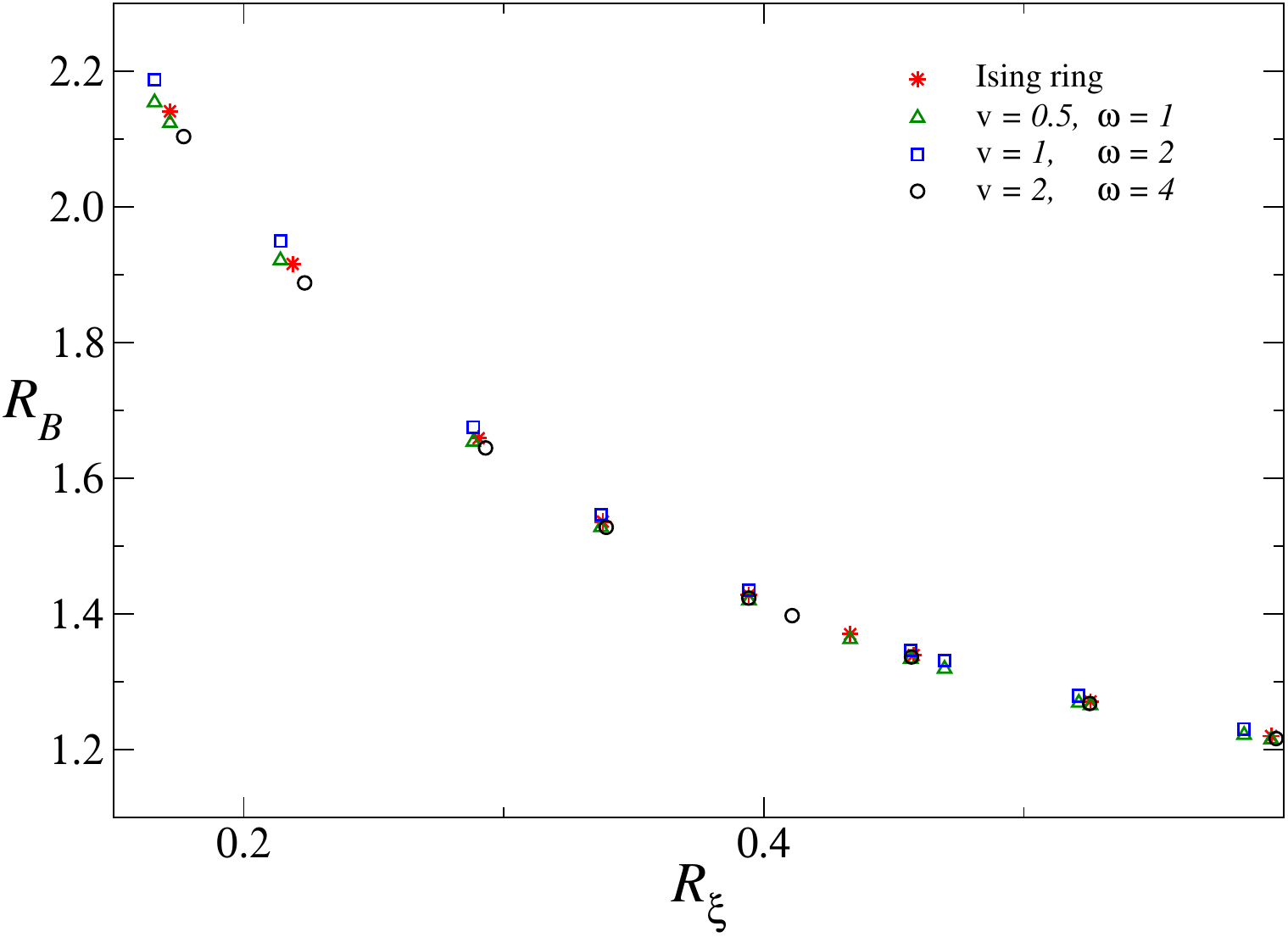}
  \caption{Numerical data of $R_B$ vs $R_\xi$ for the LOQIM, for some
    fixed values of $v$ and $\omega$ at the corresponding transition
    points, for lattice size $L=64$. For comparison we also show the
    data for the pure Ising ring (corresponding to $v=0$).  All of
    them appear to follow the universal curve of the quantum Ising
    transition for periodic boundary conditions, see
    Eq.~(\ref{rbrxi}).}
 \label{figfssising}
\end{figure}

Numerical DMRG computations show indeed that Ising transitions occur
for nonzero values of $v$ and $\omega$. In particular,
our numerical results agree with the Ising scaling behavior
of the ratio $R_\xi$ and $R_B$ defined in Sec.~\ref{obsdef}, i.e.,
\begin{eqnarray}
  &&R_\#(L, g, \omega, v) \approx {\cal R}_{\#,I}(X), \label{rxiBsca}\\
  &&X = [g-g_c(\omega,v)]L^{1/\nu},
 \label{Xgc} 
\end{eqnarray}
where $\nu=1$ (see App.~\ref{fsstheory}).  Scaling corrections are
expected to get suppressed as $L^{-3/4}$~\cite{CPV-14,RV-21}.  The
scaling functions ${\cal R}_{\#,I}$ are universal apart from a unique
trivial normalization of their argument $X$.  However, the scaling
functions depend on the type of boundary conditions. For example, for
the quantum Ising transition and periodic boundary
conditions~\cite{CPV-14,LF-08}
\begin{equation}
  {\cal R}_{\xi,I}(0) = \frac{\sqrt{6}}{2\pi} \approx 0.389848,
    \quad {\cal R}_{B,I}(0) \approx 1.43138.
  \label{rzero}
  \end{equation}
Since $R_\xi$ is monotonic when crossing the critical point, one can
rewrite $R_B$ in terms of $R_\xi$ as discussed in App.~\ref{fsstheory}:
\begin{equation}
  R_B(L, g, \omega, v) = \mathcal{B}_I(R_\xi) + O(L^{-3/4}).
  \label{rbrxi}
\end{equation}
Some results for chain sizes up to $L=64$ are reported in
Fig.~\ref{figfssising}, comparing data at finite values $v$ and
$\omega$ across critical points with the universal results for the
pure Ising ring. The agreement provides a robust evidence that the
transitions belong to the 2D Ising universality class.

\begin{figure}[!t]
  \includegraphics*[width=0.9\columnwidth]{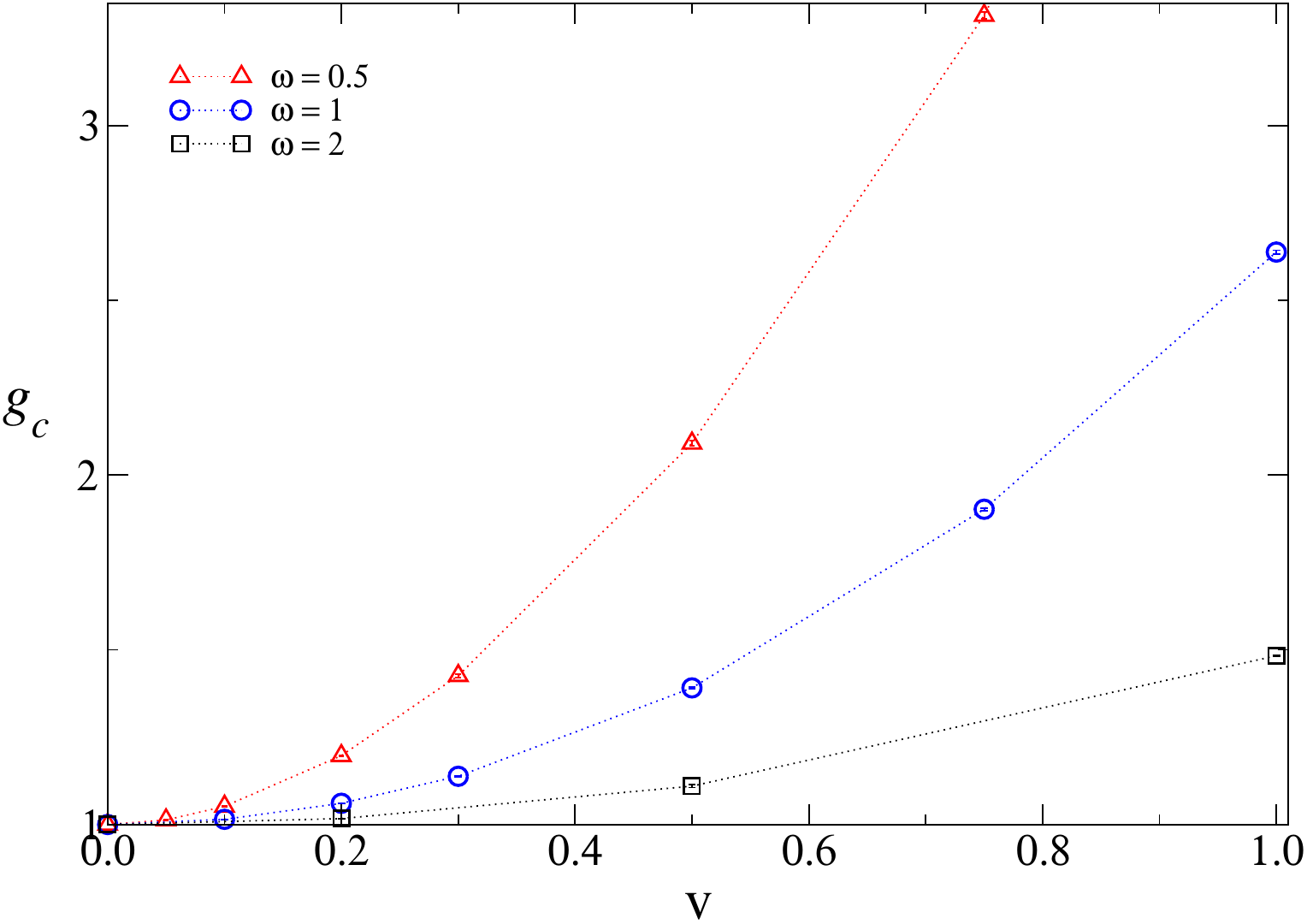}
  \caption{Estimates of the critical values $g_c(\omega,v)$ for the
    LOQIM and some values of $\omega$ and $v$. The errors on the
    estimates of $g_c(\omega,v)$ are hardly visible in the figure. The
    dotted lines are drawn to guide the eyes.}
 \label{figphadia}
\end{figure}

Having verified that the critical behavior along the transitions at
nonzero $v$ and $\omega$ belongs to the two-dimensional Ising
universality class, we can accurately determine the critical points
$g_c(\omega,v)$ by extrapolating the pseudocritical values $g_{\rm
  pc}(L)$, obtained from the relation
\begin{equation}
  R_\xi[L,g_{\rm pc}(L),\omega,v] = {\cal R}_{\xi,I}(0) = \frac{\sqrt{6}}{2\pi}.
  \label{psudocr}
 \end{equation}
They can be extrapolated using the expected asymptotic
behavior~\cite{CPV-14}
\begin{equation}
  g_{\rm pc}(L,\omega,v) \approx g_c(\omega,v) + b(\omega,v) \,
  L^{-7/4}.
  \label{gpcl}
\end{equation}
The above continuous transition line should separate the phase diagram
in ordered and disordered phases, respectively for $g<g_c$ and
$g>g_c$. In Fig.~\ref{figphadia} we show some results obtained by
extrapolating data up to $L=64$.

To describe how the quantum critical point shifts from $g_I=1$ when
$v\neq 0$, we analyze the dependence of the scaling field
$u_g=g-g_c(\omega,v)$ on small values of $v$, keeping $\omega$
finite. In particular, we investigate how the scaling field $u_g$
departs from the scaling field of the pure Ising ring, $u_g\sim
r=g-g_I$, see App.~\ref{fsstheory} and Refs.~\cite{FRV-22,RV-21} for
analogous issues.  To this end, we must account for the interaction
with the ancillary system and, hence, for its dependence on $v$. Since
the global system is invariant under a change in the sign of $v$,
$u_g$ must be an even function of $v$.\footnote{Note that the limit
of small $v$ at fixed, finite $\omega$ differs from the case
considered in Sec.~\ref{ffsscax}, where $\omega$ was rescaled as
$\omega\sim L^{-z}$. Therefore, the scaling behaviors derived in
Sec.~\ref{ffsscax} are not expected to apply at finite $\omega$.}
Requiring, in addition, analyticity with respect to the Hamiltonian
parameters, we obtain:
\begin{equation}
  u_g \approx r - c(\omega) v^2 \approx g - g_c(\omega,v),
  \label{ug}
\end{equation}
for sufficiently small $r=g-g_I$ and $v$.  Note that no terms
containing only $\omega$ must be present, since we must recover the
closed Ising-ring expression when $v=0$ for any $\omega>0$.  The
critical point occurs when $u_g=0$, thus we expect
\begin{equation}
  g_c(\omega,v) \approx g_I + c(\omega) v^2,
  \label{gcbeh}
\end{equation}
which should hold for sufficiently small values of $v$.  This behavior
is confirmed by the numerical estimates of $g_c$ for sufficiently
small values of $v$, see Fig.~\ref{figphadia}.
Note also that, using Eqs.~(\ref{rxiBsca}) and (\ref{gcbeh}), we
  obtain the scaling relation
\begin{eqnarray}
  R_\#(L, g_I, \omega, v) \approx {\cal R}_{\#,I}(v^2L),
  \label{rscagi}
  \end{eqnarray}
which was also checked numerically.

The asymptotic low-frequency behavior of $c(\omega)$ can be inferred
by matching the FSS behavior in Eq.~(\ref{rxiBsca}), expressed in
terms of the scaling variable $X=[g-g_c(\omega,v)]L^{y_r}$ at finite
$v$ and $\omega$, with the behavior expressed in terms of $Y_v$ and
$Y_\omega$ [analogous to that in Eq.~(\ref{rxiusca}) and therefore
  valid for $v\sim L^{-y_v}$ and $\omega\sim L^{-z}$].  Indeed, a
regular matching of the two behaviors requires the term
$c(\omega)v^2L^{y_r}$ in $X$ to be expressible as a function of
$Y_v=vL^{y_v}$ and $Y_\omega$ in the limit $\omega\to 0$. This
requirement yields a divergent behavior, such as
\begin{equation}
  c(\omega)\sim\omega^{-7/4} \quad {\rm for} \;\omega\to 0.
  \label{lowomec}
  \end{equation}
On the other hand, in the high-frequency limit, the oscillators tend
to stay in their ground states, effectively decoupling from the
quantum Ising ring. Therefore, we expect $c(\omega)\to 0$ as
$\omega\to\infty$.\footnote{An analysis of the small-$v$ perturbative
expansion at fixed $\omega$ shows that $c(\omega)$ is suppressed as
$c(\omega)\sim\omega^{-2}$ in the large-$\omega$ limit.}

\section{Conclusions}
\label{conclu}

We have studied the quantum behavior of many-body Ising systems,
${\cal S}$, interacting with surrounding environments, ${\cal E}$,
consisting of one or more oscillators, assuming that the global system
is in its ground state. We focus on two models: the COQIM and LOQIM,
whose Hamiltonians are reported in Eq.~(\ref{longcoH}) and
(\ref{longcoHx}), respectively.  In the COQIM, all spins of a quantum
Ising ring are homogeneously coupled to a central oscillator. In the
LOQIM model, each spin of the quantum Ising ring is locally coupled to
an independent oscillator with identical frequency. In both cases, the
oscillators couple to the longitudinal spin operators
$\hat\sigma_x^{(1)}$, which are associated with the order parameter of
the continuous transition of the isolated Ising ring. Both COQIM and
LOQIM preserve translational invariance and a global ${\mathbb Z}_2$
symmetry.

We analyze the quantum correlations within the subsystem ${\cal S}$
and study their dependence on the frequency of the oscillators in the
environment ${\cal E}$, as well as on the strength of the coupling
between ${\cal S}$ and ${\cal E}$. We use RG and FSS frameworks to
characterize the effects of ${\cal E}$ on the long-range quantum
correlations within the Ising ring, both near its quantum critical
regimes and near its first-order transition line. In particular, the
RG dimensions of the couplings between ${\cal S}$ and ${\cal E}$, $u$
in COQIM and $v$ in the LOQIM, turn out to differ at the CQT of the
quantum Ising ring, being respectively given by $y_u=15/8$ and
$y_v=11/4$.  These results allow us to determine the relevant scaling
variables and the FSS behaviors of several observables monitoring the
quantum correlations along the Ising ring.  We also report numerical
results confirming these scaling predictions.

An effective way to quantify the effects of the environment is to
monitor the decoherence susceptibility $\chi_Q$,
cf. Eq.~(\ref{chiqdef}). Away from criticality, when the quantum
correlations of the Ising ring are short-ranged for $g>g_I$, $\chi_Q$
diverges proportionally to the volume. At the CQT of the Ising ring,
however, it exhibits a significantly stronger divergence, scaling as
$\chi_Q\sim L^{15/4}$ in the COQIM and as $\chi_Q\sim L^{11/4}$ in the
LOQIM. Comparing these scaling exponents shows that the central
oscillator induces a stronger decoherence of the Ising ring than
multiple oscillators coupled locally. This power-law divergence of the
decoherence susceptibility indicates that the coherence properties of
the critical Ising ring are particularly sensitive to the coupling
with the central oscillator.

We also extend this analysis to the FOQT line of the Ising ring,
developing a scaling theory for this regime as well and testing its
predictions through numerical computations. In particular, along the
FOQT line for $g<g_I=1$, the decoherence susceptibility is found to
diverge exponentially with increasing system size $L$, scaling as
$\chi_Q\sim L^2\Delta_I(g)^{-2}$ in the COQIM and as $\chi_Q\sim
L\Delta_I(g)^{-2}$ in the LOQIM. Here, $\Delta_I(g)$ is the
exponentially suppressed gap of the Ising ring along the FOQT line,
which scales as $\Delta_I(g)\sim g^L$. These results indicate that the
effects of the interaction with the oscillators are much stronger at
the FOQT than at the CQT.

We also discuss the phase diagrams of the models in the space of
Hamiltonian parameters. In particular, for the LOQIM, the phase
diagram exhibits disordered and ordered phases separated by quantum
Ising transitions, even at finite values of both the coupling to the
oscillator environment and the oscillator frequency.

We have focused on one-dimensional quantum Ising systems coupled to
oscillators through the longitudinal spin operators
$\hat\sigma_x^{(1)}$, which drive the CQT and FOQTs of the pure
quantum Ising model. These operators are associated with the
order-parameter field at the CQT and with the magnetization
discontinuity along the FOQT lines. Alternative models can be
constructed by coupling the oscillators to the transverse spin
operators $\hat\sigma_x^{(3)}$. In this case, different scaling
behaviors are expected to emerge at the CQT of the Ising ring. In
particular, the RG perturbations associated with the oscillator
couplings are different because they are related to the energy RG
perturbation at the Ising transition. Moreover, different scenarios
are expected along the FOQT line.

Analogous behaviors to those found in the present study are expected
for higher-dimensional quantum Ising systems coupled longitudinally to
oscillators. For example, in higher-dimensional COQIMs, where the
central oscillator is again homogeneously coupled to all longitudinal
spin operators, the RG dimension of the global coupling $u$ at the
corresponding Ising CQT can be obtained through an RG analysis of the
action (\ref{globalsint}). This yields $y_u=y_h=(d+2-\eta)/2$ for
$d$-dimensional quantum Ising models (for example, $y_u\approx 2.482$
for the two-dimensional COQIM using the value $\eta\approx
0.036$~\cite{PV-02}). The case of higher-dimensional LOQIMs can be
addressed similarly by considering the corresponding effective action
(\ref{localsint}), which gives the RG dimension $y_v=(d-\eta)/2$ (for
example, $y_v\approx 1.482$ for the two-dimensional LOQIM).

Along the FOQT line of higher-dimensional quantum Ising models, with
either periodic or open boundary conditions, the FSS behavior is
expected to be analogous to that of the quantum Ising ring, with the
appropriate scaling variables generalized to higher dimensions. In
particular, these are expected to be $Z_u\propto L^d\Delta_I^{-1}$ for
COQIMs and $Z_v\propto L^{d/2}\Delta_I^{-1}$ for LOQIMs, where
$\Delta_I$ denotes the corresponding (exponentially suppressed) gap of
the quantum Ising model. These scaling variables can be derived by
mapping the systems onto effective Rabi models, obtained by projecting
onto the two lowest magnetized levels of the quantum Ising model.

Quantum dynamics in the presence of interactions with an environment
have also been investigated using various approaches (see, e.g.,
Refs.~\cite{Weiss-book, CL-83, Leggett-etal-87, WTS-04, SWT-04,
  WVTC-05, YMZ-14, ARBA-17, KMSFR-17, WSBR-18, NRV-19, RV-20,
  RV-21}). The Lindblad master equation~\cite{BP-book, RH-book}
provides a framework for describing certain dissipative interactions
without explicitly tracking the dynamics of the full
environment. Within this framework, dissipative couplings generally
act as relevant perturbations that drive the system away from the
quantum critical behavior of the isolated model~\cite{YMZ-14, NRV-19,
  RV-20, RV-21}, rendering the critical behavior of the closed system
unstable, in a manner analogous to the effects of finite
temperature. Alternative approaches to describing dissipation involve
coupling a many-body system to an infinite set of harmonic oscillators
(see, e.g., Refs.~\cite{Weiss-book, CL-83, Leggett-etal-87, WTS-04,
  SWT-04, WVTC-05}) or to a quantum measurement apparatus (see, e.g.,
Refs.~\cite{LCF-18, LCF-19, CTD-19, SRN-19, RV-20B, TPDC-24,
  MTC-25}). These types of dissipative interactions likewise act as
relevant perturbations to the critical behavior of isolated systems
and may lead to different forms of dissipation-driven criticality,
including those associated with finite-temperature effects.

We emphasize that the setting considered in this work is substantially
different: the global system is isolated and evolves unitarily, rather
than being described by an effective dissipative dynamics for a
subsystem. Consequently, the emerging scenarios are qualitatively
distinct, while still allowing 1D quantum critical behavior to be
observed in systems with short-range interactions. Possible
experimental platforms for investigating this setting include
ultracold atoms in optical lattices and trapped-ion systems, where
quantum coherence can be preserved over long timescales, see., e.g.,
Refs.~\cite{BDN-12,GB-17,Monroe-etal-21,Foss-etal-25}.

\appendix

\section{Summary of the FSS theory at quantum transitions}
\label{fsstheory}

FSS theory describes the behavior of a system close to criticality,
where the correlation length $\xi$ of the critical modes becomes
comparable to the system size $L$. It focuses on the critical regime
obtained by taking the large-$L$ limit while keeping the ratio $\xi/L$
fixed.  This regime exhibits universal features that are independent
of the microscopic details of the model and are shared by all systems
whose transitions belong to the same universality class. Although FSS
theory was originally formulated in the context of classical phase
transitions (see, e.g.,
Refs.~\cite{FB-72,Barber-83,Cardy-editor,Privman-90}), it was
subsequently extended to zero-temperature quantum transitions (see,
e.g., Refs.~\cite{CPV-14,RV-21}), where the critical behavior is
driven by quantum fluctuations.

The main ideas of FSS theory for quantum transitions can be presented
by focusing on a quantum many-body system with a single even relevant
parameter $r$ driving the transition (see, e.g., Ref.~\cite{RV-21} for
a more general discussion), such as $r=g-g_I$ in quantum Ising
systems. For simplicity, in the following we consider systems with
periodic boundary conditions, so that the finite-size systems have no
boundaries and translational invariance is preserved. The free-energy
density of a system of linear size $L$ is expected to behave as
\begin{equation}
  F(L,T,r) = F_{\rm reg}(r) + F_{\rm sing}( L, u_t,u_r, \{v_i\}),
  \label{Gsing-RG-1fss}
\end{equation}
where $L$ is the linear size of the system, $T$ is the temperature,
$F_{\rm reg}$ is a nonuniversal regular function (assumed to be
independent of $L$~\cite{CPV-14,RV-21}), and $F_{\rm sing}$ contains
the nonanalytic contributions to the quantum critical behavior. The
arguments $u_t$, $u_r$, and ${v_i}$ of $F_{\rm sing}$ are nonlinear
scaling fields associated with the temperature $T$, the deviation $r$
from the critical point, and other irrelevant parameters,
respectively. These scaling fields depend on the control parameters
$r$ and $T$, and other possible Hamiltonian parameters. However, $u_r$
and ${v_i}$ are conjectured to be independent of the temperature and
the system size~\cite{CPV-14,RV-21}. The scaling field $u_r\sim r$,
associated with $r$, is relevant and has RG dimension $y_r=1/\nu$,
where $\nu$ is the critical exponent controlling the divergence of the
length scale of the critical modes. The temperature-related scaling
field $u_t\sim T$ is also relevant, with RG dimension $y_t=z$, where
$z$ is the dynamic critical exponent governing the power-law scaling
of the gap at the quantum transition. In addition to these relevant
scaling fields, there is an infinite number of irrelevant scaling
fields ${v_i}$, with negative RG dimensions $y_i$, which give rise to
scaling corrections to the asymptotic critical behavior in the
thermodynamic limit. Following the standard notation (see, e.g.,
Ref.~\cite{PV-02}), we assume that these fields are ordered such that
$|y_1|\le |y_2|\le\ldots$. The exponent $\omega_c=-y_1>0$ then
controls the leading scaling corrections arising from irrelevant
scaling fields.

The singular part $F_{\rm sing}$ in~\eqref{Gsing-RG-1fss} satisfies a
homogeneous scaling law, which can be written
as~\cite{Cardy-editor,PV-02}
\begin{equation}
  F_{\rm sing} =  
  L^{-(d+z)} {\cal F}(L^{z} u_t, L^{y_r} u_r, 
  \{L^{y_i} v_i\}),
  \label{scalsing}
\end{equation}
where $d$ is the spatial dimension of the system.  The arguments
$\{L^{y_i} v_i \}$, corresponding to the irrelevant scaling fields,
vanish for $L\to\infty$, since $y_i$ are negative.  Thus, we can
expand $F_{\rm sing}$ as
\begin{eqnarray} 
  F_{\rm sing} &\approx&
  L^{-(d+z)} \, {\cal F}_0( L^{z} u_t, L^{y_r} u_r)
  \label{Fsing-RG} \\
  &+& v_1 L^{-(d+z+\omega_c)} \,
  {\cal F}_1(L^{z} u_t, L^{y_r} u_r),
  + \ldots
  \nonumber
\end{eqnarray}
where we only retain the contribution of the dominant (least)
irrelevant scaling fields with $y_1=-\omega_c$.

The scaling functions entering Eq.~(\ref{Fsing-RG}) are universal, up
to multiplicative normalizations and trivial rescalings of their
arguments. However, they depend on the geometry of the finite systems
under consideration and on the type of boundary conditions. The
asymptotic FSS behavior is subject to several sources of scaling
corrections~\cite{CPV-14,RV-21}. These include corrections due to
irrelevant RG perturbations, which scale as $O(L^{-\omega_c})$;
corrections arising from the analytic background contribution $F_{\rm
  reg}$ to the free energy; and corrections due to the expansion of
the scaling field $u_r$, 
\begin{equation}
  u_r = r + b_2 r^2 + ...,
  \label{urexp}
  \end{equation}
which gives rise to additional contributions of order $L^{-y_r}$ when
$r\neq 0$.

We now consider the two-point correlation function $G(x,y)$ of the
order-parameter field $\phi(x)$, whose RG dimension $y_\phi$ can be
expressed in terms of the critical exponents $z$ and $\eta$, as
$y_\phi=(d+z-2+\eta)/2$. In quantum Ising chains, the order-parameter
operator can be identified with the longitidunal spin operator $\hat
\sigma_x^{(1)}$, whose RG dimension is $y_\phi=\eta/2=1/8$. Assuming
translational invariance $G(x,y)=G(x-y)$. Its asymptotic FSS is given
by
\begin{equation}
  G(x) \approx L^{-2y_\phi} \, {\cal G}(x/L, 
  \, L^{z} u_t, L^{y_r} u_r).
  \label{gxyscaB}
\end{equation}
Corrections to this asymptotic FSS behavior for $|x|/L>0$ generally
arises from the scaling fields with negative RG dimensions, i.e., they
are $O(L^{-\omega_c})$.

We remark that, when focusing on ground-state properties, as in the
main text where the global system is assumed to be in its ground
state, we must consider the zero-temperature limit of the FSS
behaviors, corresponding to $u_t\to 0$. Consequently, the scaling
variable $L^z u_t$ can be omitted from the FSS functions describing
the above correlation functions.

Let us now consider the susceptibility and the second-moment
correlation length extracted from the correlation function of the
order-parameter operator, analogously to $\chi$ and $\xi$ defined in
Eqs.~(\ref{defchi}) and (\ref{xidef}).  Their FSS can be derived from
the FSS behavior of the two-point function (\ref{gxyscaB}), allowing
for the presence of analytical background terms, see, e.g.,
Refs.~\cite{PV-02,CPV-14,RV-21}.  For example, the FSS of $\chi$ in
the zero-temperature limit is expected to be
\begin{eqnarray}
  \chi(L,r) \approx L^{2-z-\eta} {\cal A}(L^{y_r} u_r)
+ B_\chi(r),    \label{chisclaw}
\end{eqnarray}
where the scaling function ${\cal A}$ is universal, apart from a
multiplicative factor and a normalization of the argument.  The
function $B_\chi$ is an analytic background term arising from the
contribution of short-ranged modes~\cite{CPV-14}.

Dimensionless RG invariant quantities are particularly useful to study
the critical region. Examples of such quantities are the ratios
$R_\xi=\xi/L$ and the Binder parameter $R_B$, such as those introduced
in Sec.~\ref{obsdef}. Their asymptotic FSS in the zero-temperature
limit are given by
\begin{equation}
  R_\#(r,L) \approx {\cal R}_\#(rL^{y_r}) + O(L^{-\omega_c}) +
  O(L^{-(2-z-\eta)}),
  \label{rgscapp}
\end{equation}
where ${\cal R}_\#$ are universal scaling functions apart from a
trivial normalization of the argument.  Eq.~(\ref{rgscapp}) also
implies that the crossing point of the curves for different system
sizes provides an effective method for estimating the critical
point. The dependence on the normalization of the scaling variable can
be avoided by noting that $R_\xi$ is generally a monotonic function
across the critical point and writing
\begin{equation}
  R_B(r,L) \approx \widetilde{\cal R}_B(R_\xi) + O(L^{-\omega_c}) +
  O(L^{-(2-z-\eta)}).
\label{rnrxiun}
\end{equation}
This relation is particularly useful for comparing the universality
classes of different models, since the function $\widetilde{\cal R}_B$
depends only on the universality class of the transition and on the
type of boundary conditions. Its use does not require tuning any
nonuniversal parameter, making it straightforward to compare the
universality classes of different lattice models. As before, the
$O(L^{-\omega_c})$ scaling corrections arise from the leading
irrelevant RG perturbation, while the $O(L^{-(2-z-\eta)})$ corrections
originate from the analytic background. For the quantum transition of
one-dimensional quantum Ising systems, $\omega_c=2$, so the leading
scaling corrections are those arising from the analytic background,
which scale as $O(L^{-3/4})$.

We finally remark that the description of critical behaviors is
generally more complex because additional relevant RG perturbations
may be present. In most quantum critical phenomena, for example, there
is also an {\em odd} relevant perturbation, such as the longitudinal
field $h$ in quantum Ising chains, cf. Eq.~(\ref{hedef}), whose RG
dimension is $y_h=15/8$. However, extending the above FSS theory to
more general cases is quite straightforward~\cite{RV-21}.

\section{Decoherence factor in the Rabi model}
\label{purity}

We present the derivation of Eq.~(\ref{cxrabi}), which provides the
scaling function of the decoherence susceptibility within the
effective Rabi model described by the Hamiltonian
(\ref{HgRdefglo}). The Rabi model consists of two coupled subsystems,
namely, the qubit and the oscillator. We want to compute the
decoherence factor $Q=1-{\rm Tr}\,\hat\rho_q^2$ in the limit of small
coupling between qubit and oscillator, where $\hat \rho_q$ is the
reduced density matrix of the qubit. This allows us to derive the
corresponding decoherence susceptibility $\chi_Q$, defined analogusly
to Eq.~(\ref{chiqdef}), which provides the scaling function of the
COQIM and LOQIM at the FOQTs.

We write the generic Rabi Hamiltonian as
\begin{equation}
  \hat H_{\rm Rabi} = \varepsilon \, |S_-\rangle\langle S_-| + w \,\hat
  a^\dagger \hat a + \lambda \,(\hat a+\hat a^\dagger) \tau^{(1)},
  \label{hrabi}
\end{equation}
where $\varepsilon>0$, $|S_+\rangle$ and $|S_-\rangle$ are qubit
states so that $\tau^{(3)}|S_\pm\rangle = \pm |S_\pm\rangle$, and
$\hat \tau^{(1)} |S_\pm\rangle = |S_\mp\rangle$.  We note that the
parity-like operator $\hat \Pi = (-1)^{\hat a^\dagger\hat a}\hat
\tau^{(3)}$ commutes with $\hat H_{\rm Rabi}$. Therefore, we can write
the even ground state as
\begin{equation}
  |\Psi_0\rangle=|S_+\rangle|\phi_+\rangle+|S_-\rangle|\phi_-\rangle,
  \label{psi0rabi}
\end{equation}
where the (nonnormalized) oscillator states $|\phi_+\rangle$ and
$|\phi_+\rangle$ contain respectively only even and odd boson
numbers. The reduced state of the two-level system is then diagonal,
$\hat\rho_{q}={\rm diag}(p_+,p_-)$ where   $p_+ + p_- = 1$ and
\begin{equation}
  p_\pm= \langle \Psi_0 | S_\pm \rangle \langle S_\pm | \Psi_0 \rangle = 
  \langle\phi_\pm|\phi_\pm\rangle.
\label{ppm}
\end{equation}
Therefore, the decoherence
factor is given by
\begin{equation}
  Q = 1-p_+^2-p_-^2=2p_-(1-p_-) \le 1/2.
 \label{qrabi}
\end{equation}
By the Hellmann-Feynman theorem,
\begin{equation}
  p_-= \langle \Psi_0 | S_- \rangle \langle S_- | \Psi_0 \rangle = 
  {\partial \langle \Psi_0| \hat H_{\rm Rabi} |\Psi_0\rangle
    \over \partial \varepsilon}.
  \label{pminus}
\end{equation}
The ground-state energy to the second order of the perturbative
expansion in powers of $\lambda$ can be easily computed, obtaining
\begin{eqnarray}
  \langle \Psi_0| \hat H_{\rm Rabi} |\Psi_0 \rangle
  =-{\lambda^2\over
    \varepsilon+w}+O(\lambda^3).
  \label{e0ene}
\end{eqnarray}
Then, using Eqs.~(\ref{qrabi}) and (\ref{pminus}) and fixing
$\varepsilon=1$, we obtain
\begin{eqnarray}
  Q &=&  {2\lambda^2\over(1+w)^2}+O(\lambda^3), \nonumber\\
\chi_Q &=& {\partial^2 Q\over \partial\lambda^2}\bigg|_{\lambda=0}=
      {4\over (1 + w)^2}.
\label{chiqrabi}
\end{eqnarray}

\section{Proof of the inequality (\ref{bound})}
\label{proofeqbound}

In the appendix we outline the proof of the inequality
(\ref{bound}). In the following $E_I$ is defined as the
ground-state energy of ring Hamiltonian $H_I(g,h=0)$,
cf. Eq.~(\ref{hedef}), and $E_0$ is the energy of the ground state
$|\Psi_0\rangle$ of the full Hamiltonian $H_g =\hat H_I(g,0) +\omega
\hat b^\dagger\hat b - \kappa \hat \Sigma^2$, cf. Eq.~(\ref{Hg2}).
Since each link term $\hat\sigma_x^{(1)}\hat\sigma_y^{(1)}$ and each
site term $\hat\sigma^{(3)}_x$ has eigenvalues $\pm1$, then
\begin{equation}
|E_I|\le(1+g)L.
\label{appeq0}
\end{equation}
From Eq.~(\ref{Hg2}), we can derive the inequality 
\begin{eqnarray}
  E_0 \ge E_I - \kappa L^2 \langle \Psi_0| \hat m_l^2 | \Psi_0\rangle,
  \label{appeq1}
\end{eqnarray}  
where we used $  \hat \Sigma = L \hat m_l$,
$\langle \Psi_0| \hat b^\dagger\hat b | \Psi_0\rangle\ge 0$, and
\begin{eqnarray}
    \langle \Psi_0| \hat H_I(g,0)| \Psi_0\rangle \ge E_I(g),
\label{appeq1b}
\end{eqnarray}
derived by expanding $|\Psi_0\rangle=\sum_n c_n
\,|\phi_n\rangle\otimes|n\rangle$ where $|n\rangle$ are the
eigenstates of the oscillator Hamiltonian $\hat H_o$, then
$\langle\Psi_0|\hat H_I|\Psi_0\rangle=\sum_n|c_n|^2 \langle\phi_n|\hat
H_I|\phi_n\rangle\ge E_I\sum_n|c_n|^2
\langle\phi_n|\phi_n\rangle=E_I$.
Moreover, we note that by taking the state $|\Phi\rangle$
with all spins along
direction 1 and the oscillator in the coherent state with $\hat
a|\alpha\rangle=-(uL/\omega)|\alpha\rangle$, which is annihilated
by $\hat b = \hat a + \frac{u}{\omega}\hat\Sigma$,
we also obtain
\begin{equation}
  E_0\le  \langle \Phi | H_g |\Phi\rangle = -L-\kappa L^2.
  \label{appeq1c}
  \end{equation}
Combining the above inequalities, we obtain
\begin{equation}
  1-\langle \Psi_0| \hat m_l^2 | \Psi_0\rangle \;\le\;
  {|E_I|-L\over\kappa L^2}\;\le\;{g\over\kappa L}
 \label{appeq4}
\end{equation}
for every finite $g$, $u\ne0$ and $\omega>0$. Therefore, the $\mathbb
Z_2$ symmetry is spontaneously broken, with saturated
magnetization. There is no disordered phase and no critical point at
finite $g$ for $u\ne0$.


\begin{thebibliography}{99}

\bibitem{Zurek-82} W. H. Zurek, Environment-induced superselection
  rules, Phys. Rev. D {\bf 26}, 1862 (1982).

\bibitem{Zurek-03}
  W. H. Zurek, Decoherence, einselection, and the quantum origins
  of the classical, Rev. Mod. Phys. {\bf 75}, 715 (2003).

\bibitem{Gaudin-76}
  M. Gaudin, Diagonalisation d'une classe d'Hamiltoniens de spin,
  J. Phys. (Paris) {\bf 37}, 1087 (1976).

\bibitem{PS-00}
  N. V. Prokof'ev and P. C. E. Stamp,
  Theory of the spin bath, Rep. Prog. Phys. {\bf 63}, 669 (2000).
  
\bibitem{CPZ-05} F. M. Cucchietti, J. P. Paz, and W. H. Zurek,
  Decoherence from spin environments, Phys. Rev. A {\bf 72}, 052113
  (2005).

\bibitem{QSLZS-06} H. T. Quan, Z. Song, X. F. Liu, P. Zanardi, and
  C. P. Sun, Decay of Loschmidt echo enhanced by quantum criticality,
  Phys. Rev. Lett. {\bf 96}, 140604 (2006).

\bibitem{RCGMF-07} D. Rossini, T. Calarco, V. Giovannetti,
  S. Montangero, and R. Fazio, Decoherence induced by interacting
  quantum spin baths, Phys. Rev. A {\bf 75}, 032333 (2007).

\bibitem{CFP-07} F. M. Cucchietti, S. Fernandez-Vidal, and J. P. Paz,
  Universal decoherence induced by an environmental quantum phase
  transition, Phys. Rev. A {\bf 75}, 032337 (2007).

\bibitem{YZL-07}
  Z.-G. Yuan, P. Zhang, and S.-S. Li, Loschmidt echo and Berry phase
  of a quantum system coupled to an $XY$ spin chain: Proximity
  to a quantum phase transition, Phys. Rev. A {\bf 75}, 012102 (2007).

\bibitem{CP-08} C. Cormick and J. P. Paz, Decoherence induced by a
  dynamic spin environment: The universal regime,
  Phys. Rev. A {\bf 77}, 022317 (2008).
  
\bibitem{Zurek-09} W. H. Zurek, Quantum Darwinism, Nat. Phys. {\bf 5},
  181 (2009).

\bibitem{BESSS-10}
  M. Bortz, S. Eggert, C. Schneider, R. St{\"u}bner, and J. Stolze,
  Dynamics and decoherence in the central spin model using exact methods,
  Phys. Rev. B {\bf 82}, 161308(R) (2010).
  
\bibitem{DQZ-11} B. Damski, H. T. Quan, and W. H. Zurek, Critical
  dynamics of decoherence, Phys. Rev. A {\bf 83}, 062104 (2011).

\bibitem{WL-12}
  B.-B. Wei and R.-B. Liu, Lee-Yang zeros and critical times in decoherence
  of a probe spin coupled to a bath, Phys. Rev. Lett. {\bf 109}, 185701 (2012).
  
\bibitem{NDD-12} T. Nag, U. Divakaran, and A. Dutta, Scaling of the
  decoherence factor of a qubit coupled to a spin chain driven across
  quantum critical points, Phys. Rev. B {\bf 86}, 020401(R) (2012).

\bibitem{SND-16}
  S. Suzuki, T. Nag, and A. Dutta,
  Dynamics of decoherence: Universal scaling of the decoherence factor,
  Phys. Rev. A {\bf 93}, 012112 (2016).

\bibitem{JH-17}
  R. Jafari, and H. Johannesson,  Decoherence from spin environments:
  Loschmidt echo and quasiparticle excitations,
  Phys. Rev. B {\bf 96}, 224302 (2017).

\bibitem{V-18} E. Vicari, Decoherence dynamics of qubits coupled to
  systems at quantum transitions, Phys. Rev. A {\bf 98}, 052127
  (2018).

\bibitem{FCV-19}
  E. Fiorelli, A. Cuccoli, and P. Verrucchi,
  Critical slowing down and entanglement protection,
  Phys. Rev. A {\bf 100}, 032123 (2019).
  
\bibitem{RV-19} D. Rossini and E. Vicari, Scaling of decoherence and
  energy flow in interacting quantum many-body systems, Phys. Rev. A
  {\bf 99}, 052113 (2019).

\bibitem{HGMPM-19}
  P. Haikka, J. Goold, S. McEndoo, F. Plastina, and S. Maniscalco,
  Non-Markovianity, Loschmidt echo, and criticality: A unified picture,
  Phys. Rev. A {\bf 85}, 060101(R) (2012).
  
\bibitem{LZZ-19}
  F. Liu, X. Zhou, and Z.-W. Zhou,
  Memory effect and non-Markovian dynamics in an open quantum system,
  Phys. Rev. A {\bf 99}, 052119 (2019).
  
\bibitem{LSSWY-21}
  J.-X. Liu, H.-L. Shi, Y.-H. Shi, X.-H. Wang, and W.-L. Yang,
  Entanglement and work extraction in the central-spin quantum battery,
  Phys. Rev. B {\bf 104}, 245418 (2021).

\bibitem{YZWS-25}
  H.-Y. Yang, K. Zhang, X.-H. Wang, and H.-L. Shi,
  Optimal energy storage and collective charging speedup in the
  central-spin quantum battery, Phys. Rev. B {\bf 111}, 085410 (2025).

\bibitem{LHMC-08}
  C.-Y. Lai, J.-T. Hung, C.-Y. Mou, and P. Chen,  Induced decoherence
  and entanglement by interacting quantum spin baths,
  Phys. Rev. B {\bf 77}, 205419 (2008).

\bibitem{VPM-15}
  R. Vasseur, S. A. Parameswaran, and J. E. Moore,
  Quantum revivals and many-body localization,
  Phys. Rev. B {\bf 91}, 140202(R) (2015).

\bibitem{YZ-20}
  C.-Z. Yao and W.-M. Zhang,  Probing topological states through the exact
  non-Markovian decoherence dynamics of a spin coupled to a spin bath
  in the real-time domain, Phys. Rev. B {\bf 102}, 035133 (2020).

\bibitem{FRV-22} A.  Franchi, D. Rossini, and E. Vicari, Quantum
  many-body spin rings coupled to ancillary spins: The sunburst
  quantum Ising model, Phys. Rev. E {\bf 105}, 054111 (2022).

\bibitem{FRV-22-2} A.  Franchi, D. Rossini, and E. Vicari, Decoherence
  and energy flow in the sunburst quantum Ising model,
  J.~Stat.~Mech. (2022) 083103.  

\bibitem{MS-23} A. Mitra and S. C. L. Srivastava, Sunburst quantum
  Ising model under interaction quench: entanglement and role of
  initial state coherence, Phys. Rev. E {\bf 108}, 054114 (2023).

\bibitem{FT-23} A. Franchi and F. Tarantelli, Liouvillian gap and
  out-of-equilibrium dynamics of a sunburst Kitaev ring: from local
  to uniform dissipation, Phys. Rev. B {\bf 108}, 094114 (2023).
  
\bibitem{MS-24}
  A. Mitra and S. C. L. Srivastava,  Sunburst quantum Ising battery,
  Phys. Rev. A {\bf 110}, 012227 (2024).


  
  
  
\bibitem{BYZB-20}
  S. Barbarino, J. Yu, P. Zoller, and J. C. Budich,
  Preparing atomic topological quantum matter by adiabatic nonunitary dynamics,
  Phys. Rev. Lett. {\bf 124}, 010401 (2020).

\bibitem{BBSD-21}
  S. Bhattacharjee, S. Bandyopadhyay, D. Sen, and A. Dutta,
  Bilayer Haldane system: Topological characterization and
  adiabatic passages connecting Chern phases,
  Phys. Rev. B {\bf 103}, 224304 (2021).

\bibitem{MFPH-23}
  M. Manna{\"i}, J.-N. Fuchs, F. Pi{\'e}chon, and S. Haddad,
  Stacking-induced Chern insulator, Phys. Rev. B {\bf 107}, 045117 (2023).
  
\bibitem{FPV-23} A. Franchi, A. Pelissetto, and E. Vicari, Quantum
  critical behaviors and decoherence of weakly coupled quantum Ising
  models within an isolated global system,
  Phys. Rev. E {\bf 107}, 014113 (2023).  

\bibitem{RV-26} D. Rossini and E. Vicari, Stacked quantum Ising
  systems and quantum Ashkin-Teller model, Phys. Rev. B {\bf 113},
  155143 (2026).

\bibitem{GM-11} S.~Gammelmark and K.~M{\o}lmer, Phase transitions in
  an Ising chain interacting with a single mode cavity field, New
  J. Phys. {\bf 13} 053035 (2011).

\bibitem{GM-12} S.~Gammelmark and K.~M{\o}lmer, Interacting spins in a
  cavity: Finite-size effects and symmetry-breaking dynamics,
  Phys.\ Rev.\ A {\bf 85}, 042114 (2012).

\bibitem{Zhang-etal-14}
  Y.~Zhang, L. Yu, J.-Q. Liang, G. Chen, S. Jia, and F. Nori,
Quantum phases in circuit QED with a superconducting qubit array,
  Sci.\ Rep.\ {\bf 4}, 4083 (2014).

\bibitem{RHGS-20} J.~Rohn, M.~H\"ormann, C.~Genes, and K.~P.~Schmidt,
  Ising model in a light-induced quantized transverse field,
  Phys.\ Rev.\ Research {\bf 2}, 023131 (2020).

\bibitem{SS-24}
  A.~Schellenberger and K.~P.~Schmidt,
  (Almost) everything is a Dicke model - Mapping
  non-superradiant correlated light-matter systems to
  the exactly solvable Dicke model,
  SciPost Phys.\ Core {\bf 7}, 038 (2024).

\bibitem{LHS-25}.  A.~Langheld, M.~H\"ormann, and K.~P.~Schmidt,
  Quantum phase diagrams of Dicke-Ising models by a wormhole
  algorithm, Phys.\ Rev.\ B {\bf 112}, L161123 (2025).
  
  
\bibitem{SGCS-97} S. L. Sondhi, S. M. Girvin, J. P. Carini, and
  D. Shahar, Continuous quantum phase transitions,
  Rev. Mod. Phys. {\bf 69}, 315 (1997).   

\bibitem{Sachdev-book} S. Sachdev, {\it Quantum Phase Transitions}, 2nd ed.
  (Cambridge University Press, Cambridge, 2011).

\bibitem{RV-21} D. Rossini and E. Vicari, Coherent and dissipative
  dynamics at quantum phase transitions, Phys. Rep. {\bf 936}, 1 (2021).

\bibitem{PV-24} A. Pelissetto and E. Vicari, Scaling behaviors at quantum
  and classical first-order transitions, in {\em 50 years of the
    renormalization group}, chapter 27, dedicated to the memory of
  Michael E. Fisher, edited by A. Aharony, O. Entin-Wohlman, D. Huse,
  and L. Radzihovsky, World Scientific (2024) [arXiv:2302.08238].
  

  
\bibitem{Schollwock-05}
  U. Schollw{\"o}ck, The density-matrix renormalization group,
  Rev. Mod. Phys. {\bf 77}, 259 (2005).


  
  
\bibitem{CL-83} A. O. Caldeira and A. J. Leggett, Quantum tunnelling
  in a dissipative system, Ann. Phys. {\bf 149}, 374 (1983).

\bibitem{Leggett-etal-87}
  A. J. Leggett, S. Chakravarty, A. T. Dorsey,
  M. P. A. Fisher, A. Garg, and W. Zwerger, Dynamics of the
  dissipative two-state system, Rev. Mod. Phys. {\bf 59}, 1 (1987).

\bibitem{AF-09} A. Alvermann and H. Fehske, Sparse polynomial space
  approach to dissipative quantum systems: Application to the
  sub-Ohmic spin-boson model, Phys. Rev. Lett. {\bf 102},  150601 (2009).

  
\bibitem{WRVB-09} A. Winter, H. Rieger, M. Vojta, and R. Bulla, Quantum
  phase transition in the sub-Ohmic spin-boson model: Quantum Monte
  Carlo study with a continuous imaginary time cluster algorithm,
  Phys. Rev.  Lett. {\bf 102}, 030601 (2009).

\bibitem{GWD-12} C. Guo, A. Weichselbaum, and J. von Delft, and
  M. Vojta, Critical and strong-coupling phases in one- and two-bath
  spin-boson models, Phys. Rev. Lett. {\bf 108}, 160401 (2012).

\bibitem{Vojta-12} M. Vojta, Numerical renormalization group for the
  sub-Ohmic spin-boson model: A conspiracy of errors, Phys. Rev. B
  {\bf 85}, 115113 (2012).

\bibitem{WLA-22} M.~Weber, D.~J.~Luitz, and F.~F.~Assaad,
  Dissipation-Induced Order: The $S =1/2$ Quantum Spin Chain Coupled to
  an Ohmic Bath, Phys.\ Rev.\ Lett.\ {\bf 129}, 056402 (2022).

  
\bibitem{WTS-05} P. Werner, M. Troyer, and S. Sachdev, Quantum spin
  chains with site dissipation, J. Phys. Soc. Jpn.  Suppl. {\bf 74},
  67 (2005).
  
\bibitem{WVTC-05} P. Werner, K. V\"olker, M. Troyer, S. Chakravarty,
  Phase diagram and critical exponents of a dissipative Ising spin
  chain in a transverse magnetic field, Phys. Rev. Lett. {\bf 94},
  047201 (2005).

\bibitem{WT-05} P. Werner, M. Troyer, Cluster Monte Carlo algorithms
  for dissipative quantum systems, Prog. Theor.  Phys. Suppl. {\bf 160},
  395 (2005).

\bibitem{Rabi-36} I.~I.~Rabi, On the Process of Space Quantization,
  Phys.\ Rev.\ {\bf 49}, 324 (1936); Space Quantization in a Gyrating
  Magnetic Field, Phys. Rev. {\bf 51}, 652 (1937);

\bibitem{Braak-11} D.~Braak, Integrability of the Rabi Model,
  Phys.\ Rev.\ Lett.\ {\bf 107}, 100401 (2011);

\bibitem{HPP-15} M.-J.~Hwang, R.~Puebla, and M.~B.~Plenio, Quantum
  Phase Transition and Universal Dynamics in the Rabi Model,
  Phys.\ Rev.\ Lett.\ {\bf 115}, 180404 (2015).

  

\bibitem{LSM-61} E. Lieb, T. Schultz, and D. Mattis, Two soluble models of
  an antiferromagnetic chain, Ann. Physics {\bf 16}, 407 (1961).

\bibitem{Katsura-62} S. Katsura, Statistical mechanics of the
  anisotropic linear Heisenberg model, Phys. Rev. {\bf 127}, 1508
  (1962); (Erratum) Phys. Rev. {\bf 129}, 2835 (1963).

  
\bibitem{Pfeuty-70} P. Pfeuty, The one-dimensional Ising model with a
  transverse field, Ann. Physics {\bf 57}, 79 (1970).

\bibitem{BMD-70} E. Barouch, B. M. McCoy, and M. Dresden, Statistical
  Mechanics of the $XY$ model. I, Phys. Rev. A {\bf 2}, 1075 (1970).  
  
\bibitem{BG-85} T. W. Burkhardt and I. Guim, Finite-size scaling of the
  quantum Ising chain with periodic, free, and antiperiodic boundary
  conditions, J. Phys. A: Math. Gen. {\bf 18}, L33 (1985).

  \bibitem{NielsenChuang}
  M. A. Nielsen and I. L. Chuang, {\em Quantum Computation and Quantum
  Information}, (Cambridge University Press, Cambridge, 2010).

\bibitem{CPV-14} M. Campostrini, A. Pelissetto, and E. Vicari,
  Finite-size scaling at quantum transitions, Phys. Rev. B {\bf 89},
  094516 (2014).

  
 \bibitem{CHPV-02} M. Caselle, M. Hasenbusch, A. Pelissetto, and
  E. Vicari, Irrelevant operators in the two-dimensional Ising model,
  J. Phys. A: Math. Gen. {\bf 35}, 4861 (2002). 

\bibitem{PV-02} A. Pelissetto and E. Vicari, Critical phenomena and
  renormalization group theory, Phys. Rep. {\bf 368}, 549 (2002).

  

\bibitem{CNPV-14} M. Campostrini, J. Nespolo, A. Pelissetto, and
  E. Vicari, Finite-size scaling at first-order quantum transitions,
  Phys. Rev. Lett. {\bf 113}, 070402 (2014).

 \bibitem{PRV-18-fo}
  A. Pelissetto, D. Rossini, and E. Vicari,
  Finite-size scaling at first-order quantum transitions when boundary
  conditions favor one of the two phases, 
  Phys. Rev. E {\bf 98}, 032124 (2018).



\bibitem{RV-18} D. Rossini and E. Vicari, Ground-state fidelity at
  first-order quantum transitions, Phys. Rev. E {\bf 98}, 062137
    (2018).



  
\bibitem{LF-08}  
A. Lamacraft and P. Fendley,
Order Parameter Statistics in the Critical Quantum Ising Chain,
Phys. Rev. Lett. {\bf 100}, 165706 (2008).


\bibitem{Weiss-book} U. Weiss, {\em Quantum dissipative systems}
  (World Scientific, Singapore, 2012).


\bibitem{WTS-04} P. Werner, M. Troyer, and S. Sachdev, Quantum spin
   chains with site dissipation, J. Phys. Soc. Jpn. Suppl. {\bf 74},
   67 (2005).

\bibitem{SWT-04} S. Sachdev, P. Werner, and M. Troyer, Universal
  conductance of nanowires near the superconductor-metal quantum
  transition, Phys. Rev. Lett. {\bf 92}, 237003 (2004).
     

\bibitem{YMZ-14} S. Yin, P. Mai, and F. Zhong, Nonequilibrium quantum
  criticality in open systems: The dissipation rate as an additional
  indispensable scaling variable, Phys. Rev. B {\bf 89}, 094108
  (2014).
  
\bibitem{ARBA-17} O. Alberton, J. Ruhman, E. Berg, and E. Altman, Fate
  of the One Dimensional Ising Quantum Critical Point Coupled to a
  Gapless Boson, Phys. Rev. B {\bf 95}, 075132 (2017).
  
\bibitem{KMSFR-17}
  M. Keck, S. Montangero, G. E. Santoro, R. Fazio, and D. Rossini,
  Dissipation in adiabatic quantum computers: lessons from an exactly
  solvable model, New. J. Phys. {\bf 19}, 113029 (2017).

\bibitem{WSBR-18} H. Weisbrich, C. Saussol, W. Belzig, and
  G. Rastelli, Decoherence in the quantum Ising model with transverse
  dissipative interaction in the strong coupling regime, Phys. Rev. A
  {\bf 98}, 052109 (2018).

\bibitem{NRV-19} D. Nigro, D. Rossini, and E. Vicari, Competing
  coherent and dissipative dynamics close to quantum criticality,
  Phys. Rev. A {\bf 100}, 052108 (2019); D. Rossini and E. Vicari,
  Scaling behavior of stationary states arising from dissipation at
  continuous quantum transitions, Phys. Rev. B {\bf 100}, 174303
  (2019).

\bibitem{RV-20} D. Rossini and E. Vicari, Dynamic Kibble-Zurek scaling
  framework for open dissipative many-body systems crossing quantum
  transitions, Phys. Rev. Res. {\bf 2}, 023211 (2020).

\bibitem{BP-book} H.-P. Breuer and F. Petruccione, {\em The Theory of
  Open Quantum Systems} (Oxford University Press, New York, 2002).

\bibitem{RH-book} A. Rivas and S. F. Huelga, {\em Open Quantum Systems:
  An Introduction} (SpringerBriefs in Physics, Springer, 2012).

\bibitem{LCF-18}
  Y. Li, X. Chen, and M. P. A. Fisher, Quantum Zeno effect and the
  many-body entanglement transition, Phys. Rev. B {\bf 98}, 205136 (2018).

\bibitem{LCF-19}
  Y. Li, X. Chen, and M. P. A. Fisher, Measurement-driven entanglement
  transition in hybrid quantum circuits, Phys. Rev. B {\bf 100}, 134306 (2019).
  
\bibitem{CTD-19}
  X. Cao, A. Tilloy, and A. De Luca, Entanglement in a fermion chain
  under continuous monitoring, SciPost Phys. {\bf 7}, 24 (2019).
  
\bibitem{SRN-19}
  B. Skinner, J. Ruhman, and A. Nahum, Measurement-induced phase transitions
  in the dynamics of entanglement, Phys. Rev. X {\bf 9}, 031009 (2019).

\bibitem{RV-20B}
  D. Rossini and E. Vicari, Measurement-induced dynamics of many-body
  systems at quantum criticality, Phys. Rev. B {\bf 102}, 035119 (2020).
  
\bibitem{TPDC-24}
  M. Tsitsishvili, D. Poletti, M. Dalmonte, and G. Chiriac{\`o},
  Measurement induced transitions in non-Markovian free fermion ladders,
  SciPost Phys. Core {\bf 7}, 011 (2024).

\bibitem{MTC-25}
  C. Muzzi, M. Tsitsishvili, and G. Chiriac{\`o},
  Entanglement enhancement induced by noise in inhomogeneously
  monitored systems Phys. Rev. B {\bf 111}, 014312 (2025).

\bibitem{BDN-12}  
I. Bloch, J. Dalibard, and S. Nascimb\`ene,
Quantum simulations with ultracold quantum gases,
Nat. Phys. {\bf 8}, 267 (2012).
  
\bibitem{GB-17}  
C. Gross and I. Bloch,
Quantum simulations with ultracold atoms in optical lattices
Science {\bf 357}, 995 (2017).
  
\bibitem{Monroe-etal-21}
  C. Monroe, W. C. Campbell, L.-M. Duan,
Z.-X. Gong, A. V. Gorshkov, P. W. Hess, R. Islam, K. Kim,
  N. M. Linke, G. Pagano, P. Richerme, C. Senko, and N. Y. Yao,
  Programmable quantum simulations of spin systems with trapped ions,
  Rev. Mod. Phys. {\bf 93}, 025001 (2021).

\bibitem{Foss-etal-25} M. Foss-Feig, G. Pagano, A. C. Potter, and
  N. Y. Yao, Progress in Trapped-Ion Quantum Simulation Annual Review
  of Condensed Matter Physics {\bf 16}, 145 (2025).

  
\bibitem{FB-72}
  M. E. Fisher and M. N. Barber,
  Scaling theory for finite-size effects in the critical region,
  Phys. Rev. Lett. {\bf 28}, 1516 (1972).
  
\bibitem{Barber-83} M. N. Barber, Finite-size scaling, in {\em Phase
  transitions and critical phenomena}, vol. 8, p. 145, edited by 
  C. Domb and J. L. Lebowitz (Academic Press, London, 1983).

\bibitem{Cardy-editor} J. Cardy (Ed.) 
  {\em Finite-size scaling}
  (North Holland, Amsterdam, 1988).

  
\bibitem{Privman-90} V. Privman (Ed.), 
  {\em Finite size scaling and numerical simulation
  of statistical systems} (World Scientific,
  Singapore, 1990).





  
\end{thebibliography}
\end{document}